\documentclass[%
 reprint,
 amsmath,amssymb,
 aps,soul,
pre,
floatfix,
]{revtex4-2}

\usepackage{graphicx}
\graphicspath{{./}{reworked_figures_1p5km/}}
\usepackage{booktabs}
\usepackage{dcolumn}
\usepackage{bm}
\usepackage[dvipsnames]{xcolor}
\usepackage{hyperref}
\hypersetup{
    colorlinks=true,
    linkcolor=MidnightBlue,
    citecolor=ForestGreen,
    filecolor=magenta,
    urlcolor=cyan,
    breaklinks=true,
    bookmarksnumbered=true,
    pdfpagemode=UseOutlines,
}
\renewcommand{\selectlanguage}[1]{}
\usepackage[expansion=false]{microtype}
\newcommand{\E}{\mathbb{E}}
\newcommand{\dd}{\mathrm{d}}
\newcommand{\He}{\mathrm{He}}

\usepackage{lipsum}
\makeatletter
\newcommand*{\balancecolsandclearpage}{%
  \close@column@grid
  \cleardoublepage
  \twocolumngrid
}
\newcommand{\slopemeas}{-2.2}  
\newcommand{\bmeas}{3.2}       
\newcommand{\hurst}{0.6}       

\begin{document}

\preprint{APS/123-QED}

\title{Threshold sampling of the auroral electric field: \\ coherent radar echo detection as a Cox process}

\author{Magnus F Ivarsen}
\email{Contact: magnus.fagernes@gmail.com}
\affiliation{Department of Physics and Engineering Physics, University of Saskatchewan, Saskatoon, Canada}%

\author{Devin R Huyghebaert}
\altaffiliation{Department of Physics and Engineering Physics, University of Saskatchewan, Saskatoon, Canada}%
\affiliation{Leibniz Institute of Atmospheric Physics, K\"{u}hlungsborn, Germany}

\author{Glenn C Hussey}
\affiliation{Department of Physics and Engineering Physics, University of Saskatchewan, Saskatoon, Canada}%

\begin{abstract}
Coherent radar echoes from auroral electrojets occur only where the electric field exceeds the Farley–Buneman instability threshold; a point-target imaging radar aimed at the E-region ionosphere (90--130~km altitude) therefore records a threshold sample of the ionospheric electric field, by way of detecting and locating the plasma turbulence driven by the field. We model the echo rate as a Cox process, a Poisson process whose rate is a function of the electric field, itself a monotone transform of a Gaussian random field. We demonstrate that the static structure factor of the echo positions is a power series in the autocorrelation of the Gaussian driving field. The series holds for any response of the echo rate above the plasma instability threshold; the arrangement of the echoes therefore contains the correlations of the field at every scale. The power spectral index of this arrangement carries over when the echo density rises continuously from the threshold, and is flattened by the field's Hurst exponent when the turbulent regions populate abruptly. We show that a radar point-cloud accumulated over 16~s contains imprints of the spectral index, the turbulent onset, and the apparent motion of the radar echoes. We identify and describe this imprint in synthetic draws of echo locations, passed through the radar's estimator, demonstrating that the relative motion of the echoes steepens the overall spectral index of a continuous onset by 0.1 to 0.5 with respect to the field's index. We test the stochastic model against 150 conjunctions
with the Swarm satellites: where the echo regions drift slower than about
0.5~km/s, the radar and satellite indices agree in aggregate in every
fitted wavenumber sub-band. Conversely, the two instruments differ during events where the echo regions drift faster than around 0.5 km/s. The Cox process thus reproduces, in aggregate, the second-order statistics of coherent radar point-clouds, and where the echo regions drift slowly, the echo positions alone return the spectral index of the auroral electric field, within a predictable error.
\end{abstract}

\maketitle

\section{Introduction}

Many observations of fields in nature and in laboratories are in fact observations of locations where that field exceeds a level. A digital correlator records the sign of a voltage, and the correlation of the \textit{clipped} signal is a known function of the correlation of the \textit{unclipped} signal \cite{vanvleckSpectrumClippedNoise1966}, which incoherent-scatter radar experiments of Earth's ionosphere inverts as routine \cite{hagenDigitalcorrelationTechniquesRadio1973}. A real or simulated galaxy survey records where the primordial density exceeded the collapse threshold \cite{kaiserSpatialCorrelationsAbell1984,bardeenStatisticsPeaksGaussian1986}, and a porous condensed matter medium is modelled as the level set of a Gaussian field \cite{berkScatteringPropertiesModel1987,teubnerLevelSurfacesGaussian1991}. In each case the recorded pattern retains some properties of the field exactly and others only through the response at the threshold.

\begin{figure*}
    \centering
    \includegraphics[width=\textwidth]{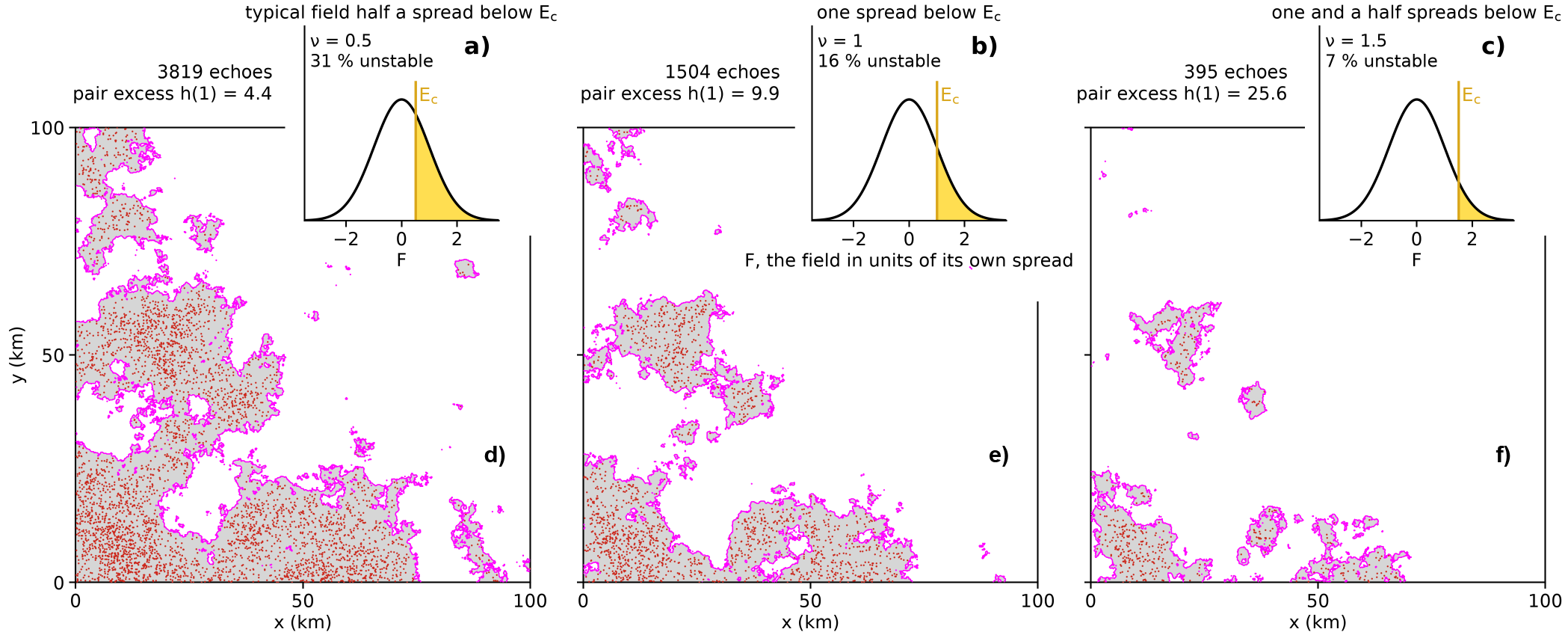}
    \caption{\label{fig:threshold} The threshold level $\nu$. (a)--(c) The distribution of the standardised field $F$ with the threshold $E_c$ at $\nu = 0.5$, 1 and 1.5, where it falls for an electrojet whose typical field lies half a spread, one spread and one and a half spreads below $E_c$. The shaded tail is the unstable fraction $Q(\nu)$, 31, 16 and 7 percent, whatever the amplitude distribution $T$. (d)--(f) A 100-km window of one realisation of the field of Fig.~\ref{fig:mechanism} cut at the three levels: the excursion set $F > \nu$ (grey) with its boundary (magenta) and one image of Cox echoes under the continuous onset (red), drawn as Poisson counts of mean $\lambda_0 (F - \nu)_+$ per cell with $\lambda_0$ the same in all three, set for 1500 echoes at $\nu = 1$. The same pattern sampled at a higher level holds fewer echoes in fewer patches, and the pair excess at zero separation, $h(1) = \langle g^2\rangle/\langle g\rangle^2 - 1$, which sets the amplitude of $S - 1$, rises from 4.4 to 26.}
\end{figure*}

The auroral electrojet, the turbulent plasmas that occur around aurorae in Earth's polar regions, provides a natural instance in which the threshold is a \textit{known plasma instability} and the field being sampled is the electric field that penetrates the ionosphere from the magnetosphere \cite{wiltbergerEffectsElectrojetTurbulence2017}. In the auroral E-region, between 90 and 130~km altitude, the Farley-Buneman (FB) instability grows only where the electron drift exceeds a value close to the ion-acoustic speed, that is, where the electric field (perpendicular to the geomagnetic field) exceeds a critical value near 20~mV/m \cite{farleyPlasmaInstabilityResulting1963,bunemanExcitationFieldAligned1963,st-mauriceNarrowWidthFarleyBuneman2023}. The metre-scale density waves that result scatter very high-frequency (VHF) radio waves by Bragg-like reflection \cite{st-maurice_nonlocal_1985,fejerHighLatitudeEregion1987,oppenheimFirstKinetic3D2026}, and a digital imaging radar resolves thousands of such echoes across an extended field of view \cite{hysell_imaging_2008,huyghebaertICEBEARAlldigitalBistatic2019,lozinskyICEBEAR3DLowElevation2022}. We reiterate, the radar sees the electrojet \textit{only} where the field exceeds threshold, so the imaged echo positions form an excursion set of the electric field. The \textsc{icebear} 3D radar \cite{huyghebaertICEBEARAlldigitalBistatic2019} locates each echo in
three dimensions once per second \cite{lozinskyICEBEAR3DLowElevation2022}. 

This paper follows a recent shift in coherent radar analysis from ensemble Doppler spectra at the \textit{microscopic} (several-meter-scale) Bragg scale to \textit{macroscopic} (several-kilometer-scale) point-cloud analysis \cite{ivarsenAlgorithmSeparateIonospheric2023,ivarsenDistributionSmallScaleIrregularities2023,ivarsen_point-cloud_2024}. The shift entails that the turbulence physics pertaining to FB waves obtainable from the microscopic Bragg scale is treated as a threshold-dependent \textit{measurement}, and builds upon decades of work showing that FB waves quickly grow to maximum amplitude, saturate, and decay to threshold conditions \cite{st.-mauriceNewNonlinearApproach2001,drexlerNewInsightsNonlocal2002,st-mauriceSmallScaleIrregularities2009,oppenheimFirstKinetic3D2026}, thereby effectively heating up the plasma's electrons \cite{st-mauriceRevisitingBehaviorERegion2021}. Instead of pertaining to the turbulence physics of the electrojets, a point-cloud analysis of radar echoes pertains to the physics of the \textit{magnetosphere-ionosphere coupling}. This coupling is mediated and constrained by a field-parallel transfer of energy \cite{keilingGlobalMorphologyWave2003,keilingAssessingGlobalAlfven2019}, where the transmission, absorption, and reflection of Alfv\'en waves play an outsize role \cite{chaston_how_2007,chaston_imaging_2026}.

The method builds on recent work with ground-based radar experiments of the atmosphere and ionosphere. The second-order spatial statistics of the atmospheric winds have been recovered from sparse, irregularly placed radar data by treating scatter as samples of a velocity field.
Notably, Vierinen et al. \cite{vierinenObservingMesosphericTurbulence2019} estimated this field's structure, via the correlation function, in the case of neutral winds, using line-of-sight Doppler samples from specular meteor trails to invert the second-order statistics of the wind field without first solving for vector velocities. Poblet et al. \cite{pobletHorizontalCorrelationFunctions2023,pobletThirdOrderStructureFunctions2024} applied the same construction to horizontal correlation and structure functions of mesosphere--lower-thermosphere wind observations. Separately, spatial correlation within the radar echo point-clouds from the \textsc{icebear} 3D radar was obtained with Monte Carlo modelling of the echo distribution \cite{ivarsenDistributionSmallScaleIrregularities2023,ivarsenMeasuringSmallscalePlasma2023,ivarsen_turbulence_2024-1}, building on an implementation to cosmological surveys \cite{ivarsenDistinguishingScreeningMechanisms2016}.

\begin{figure*}[t]
  \includegraphics[width=\textwidth]{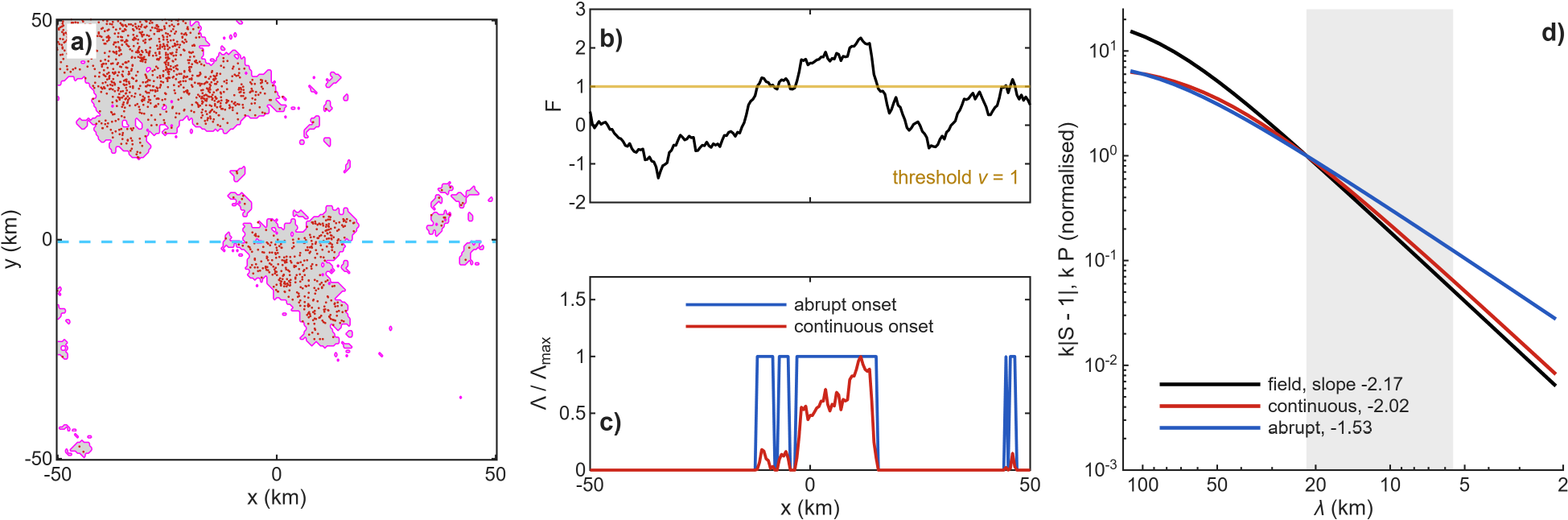}
  \caption{\label{fig:mechanism} How the onset at the threshold sets the echo pattern's index. (a) One realisation of a Gaussian field, drawn by filtering white noise with the von K\'arm\'an spectrum of Eq.~(\ref{eq:vk}) ($\beta = \bmeas$, outer wavelength 128~km) on a periodic 256-km box of 0.5-km cells; the central 100~km is shown, with the excursion set at $\nu = 1$ (grey, its boundary in magenta; the middle level of Fig.~\ref{fig:threshold}) and one image of Cox echoes under the continuous onset (red), drawn cell by cell as Poisson counts of mean $\lambda_0 (F - \nu)_+$ with $\lambda_0$ set for 1500 echoes. (b) The field along the dashed cut, with the threshold. (c) The echo density along the cut for an abrupt onset (blue), which jumps at the edge of the excursion set, and a continuous one (red), which rises from zero. (d) $k|S-1|$ of the echo pattern for both onsets and $kP$ of the field, from Eq.~(\ref{eq:corr}) evaluated in closed form for the same spectrum (Appendix~\ref{app:numerics}), normalised at 22~km; slopes over 5.5--22~km (shaded), fitted as the data are.}
\end{figure*}

The present paper, in turn, builds on the foregoing foundational works, by explicitly modelling the observed coherent radar echo rate using the statistical mechanics of point-processes. This model approaches the magnetosphere-ionosphere coupling by describing the penetrating electric field felt by an observer local to the auroral E-region as a function of a Gaussian random field $F$. In concrete terms, let $E(\mathbf{x})$ be the magnitude of the electric field in the plane perpendicular to the geomagnetic field at a reference altitude, at position $\mathbf{x}$ in that plane, and let $E_c$ be the
FB instability threshold (around 20~mV/m). We write,
\begin{equation} \label{eq:cox0}
    E = T(F),
\end{equation}
with $T$ a monotone increasing function and $F$ a random field of zero mean and unit variance whose joint distributions are Gaussian. Figure~\ref{fig:threshold} shows what this standardisation does: the fixed threshold $E_c$ falls at a level of $F$ that varies from event to event depending on the distribution of the driving field, a distribution that remains embedded in the pair correlations of the excursion set.

Eq.~(\ref{eq:cox0}) is the foundational step in the present investigation: with it, the echo rate is a \textit{Cox process} (Sec.~\ref{sec:cox}), whose static structure factor is a power series in the field $F$'s autocorrelation (Sec.~\ref{sec:sf}). For an echo density that rises continuously from the threshold, the index of that structure factor is the index of the field $F$; for one that switches on abruptly, it is shallower by a known amount (Sec.~\ref{sec:index}, Fig.~\ref{fig:mechanism}). The radar, \textsc{icebear} 3D, in this paper measures the structure factor of static point-clouds, accumulated over 16~s without taking the apparent motion of the echo regions into account (Sec.~\ref{sec:meas}). Since the clouds move and evolve within that time, uncertainty is introduced on the smallest scales available. Section~\ref{sec:sim} models the average correlations that such a measurement returns, and the observations (Sec.~\ref{sec:obs}) compare them with Swarm magnetic-perturbation spectra in 150 conjunctions. Here, we can already point out that single space-ground conjunctions vary, as each instrument collects \textit{in-situ} samples of a turbulent plasma under its own circumstances; but the statistical aggregates of data from the \textit{in-situ} and remote-sensing instruments agree to an appreciable degree. Sorting the conjunctions by the drift speed of their echo regions, measured separately by tracking the regions \cite{ivarsen_point-cloud_2024}, specifies when the instruments agree: where the regions drift slower than about 0.5~km/s; they depart where the echo clusters drift faster, by about the error the model predicts for motion within a window (Fig.~\ref{fig:speed}). The auroral electric field's index is thus estimable by aggregating static radar point-clouds.

\section{Theory}
\label{sec:theory}

\subsection{The echo rate as a Cox process}
\label{sec:cox}

In Eq.~(\ref{eq:cox0}), only the dependence structure of the field is assumed Gaussian; its amplitude distribution, carried by $T$, is free. The excursion set $\{E > E_c\}$ is then the set $\{F > \nu\}$ with $\nu=T^{-1}(E_c)$, the threshold in units of the field's own spread, that is, the level at which $E_c$ falls in the field's own distribution. Since $F$ is standard normal, the fraction of the envelope above threshold is fixed by $\nu$ alone, whatever $T$ (Sec.~\ref{sec:index}, Fig.~\ref{fig:threshold}a--c). The correlation that the point-set adheres to is that of the Gaussianised field \cite{ivarsenDistinguishingScreeningMechanisms2016,ivarsenDistributionSmallScaleIrregularities2023},
\begin{equation}
    \rho(\mathbf{r}) = \langle F(\mathbf{x})\, F(\mathbf{x}+\mathbf{r}) \rangle.
\end{equation}
Any pointwise monotone distortion of the physical field is absorbed into $T$ and leaves $\rho$ untouched. This includes the clamping of the field inside echo regions by wave heating and anomalous conductivity \cite{schlegelAnomalousHeatingPolar1981,dimantMagnetosphereionosphereCouplingRegion2011,st.-mauriceNewNonlinearApproach2001}, which compresses the excess of the field above threshold \cite{chauUnusualRegionFieldaligned2016,st.-mauriceTheoreticalFrameworkChanging2016,st-mauriceNarrowWidthFarleyBuneman2023}. The same effective clamp holds the phase speed of the waves near the heated ion-acoustic speed whatever the drift \cite{nielsen_first_1983,nielsenCoherentRadarDoppler1985,bahcivanPlasmaWaveHeating2007,oppenheim_kinetic_2013}, so the Doppler speed of an echo does not carry the excess. The field $F$ in Eq.~(\ref{eq:cox0}) is the driving field, and the echoes sample it by their positions, not Doppler speeds.

The expected areal density of echoes is,
\begin{equation} \label{eq:cox}
    \Lambda(\mathbf{x}) = \lambda_0\, g\big(F(\mathbf{x})\big),
\end{equation}
with $\lambda_0$ a density scale and $g \ge 0$ the link, a response that vanishes for
$F < \nu$. Conditional on the field, the echoes of one 1-s image are a Poisson process
of rate $\Lambda$, a Cox process \cite{coxStatisticalMethodsConnected1955,daleyIntroductionTheoryPoint2006}. The Poisson premise rests on the short life-times of the metre-scale turbulence compared with the driver \cite{prikryl_doppler_1988,prikryl_evidence_1990,drexlerNewInsightsNonlocal2002,ivarsenExcursionsetStructureFactor2026}, leading to the turbulence being described as ephemeral \cite{ivarsen_deriving_2024}. The link $g$ describes the density of resolved echoes, the composite of nature's onset of the instability with the radar's detection cut. Figure~\ref{fig:mechanism}a) shows one such image: the excursion set of a synthetic field (grey) and the echoes a Cox process places inside it (red dots).

The premise holds where the radar is able to detect backscatter echoes to begin with. An echo requires a near-perpendicular magnetic aspect angle (the angle difference between the radar look direction and the geomagnetic field), and backscatter power above the noise floor, criteria that trace out a slowly varying envelope inside the field of view (see Figure~2b in Ref.~\cite{ivarsen_turbulence_2024}). The static estimate of Sec.~\ref{sec:meas} does not remove this envelope, as we cannot know its true extent. Across an echo cluster this envelope varies slowly and so acts as a window on the cluster, whose effect lies mainly at scales approaching the cluster's own size, above the band fitted here. A tracked analysis can remove the envelope to first order by subtracting the expected count of each echo region from the pair counts \cite{ivarsenExcursionsetStructureFactor2026}.

\subsection{The static structure factor}
\label{sec:sf}

The pair correlation of the echoes, $h(\mathbf{r})$, is the fractional excess over chance of finding a second echo at separation $\mathbf{r}$ from a first. Because $g$ acts point by point,
\begin{equation} \label{eq:corr}
    h(\mathbf{r}) = \frac{\langle g(F_1)\, g(F_2) \rangle}{\langle g(F) \rangle^2} - 1
= \sum_{n \ge 1} A_n\, \rho(\mathbf{r})^n,
\end{equation}
with, 
\begin{equation}
    A_n = \frac{c_n^2}{n!\, c_0^2},
\end{equation}
where $c_n = \langle g(F)\, \He_n(F) \rangle$ are the projections of the link on the Hermite polynomials (Mehler's formula \cite{mehlerUeberEntwicklungFunction1866}; Appendix~\ref{app:hermite}) and $c_0 = \langle g(F) \rangle$ is the mean of the link, the mean echo density in units of $\lambda_0$. The link sets the coefficients and the field sets $\rho$. The static structure factor that the radar estimates is then,
\begin{equation}
    S(\mathbf{k}) - 1 = \Lambda_0\, \hat h(\mathbf{k}),
\end{equation}
with $\Lambda_0 = \lambda_0 c_0$ the mean density and the unity the shot noise of a finite point set.

The physical constraints outlined so far permit two different links. An abrupt onset is the \textit{indicator} link $g = \mathbb{1}(F > \nu)$; a continuous one is the \textit{ramp} link $g = (F - \nu)_+$, in which the echo density grows linearly with the excess above $E_c$. Turbulence theory favours the continuous onset. At marginal stability the growth rate vanishes \cite{fejer_ionospheric_1980}, and the range of flow and aspect angles over which waves grow opens from zero as the field exceeds the threshold. Growth ends when the non-local increase of the aspect angle drives the waves back to the threshold speed \cite{drexlerNewInsightsNonlocal2002,st.-mauriceNewNonlinearApproach2001}, so the amplitude a wave reaches vanishes at the threshold. Above the threshold that amplitude saturates within a few growth times, and the phase speed with it, so neither can grow with the excess of the field above threshold: whatever the driver does above $E_c$ \textit{must} appear in the number of waves, that is, in the density of echoes. The wave energy is lost through parallel electric fields \cite{drexlerNewInsightsNonlocal2002,bahcivanGenerationLargeWave2010}, at a rate equal to the anomalous dissipation of the driving current \cite{buchertEffectElectrojetIrregularities2006}, and the resulting electron heating rises continuously above the threshold \cite{st-mauriceRevisitingBehaviorERegion2021}, as does the occurrence of coherent echoes \cite{prikryl_doppler_1988,prikryl_evidence_1990,ivarsen_characteristic_2025}. The Hermite coefficients of the two links are straightforward (Appendix~\ref{app:hermite}),
\begin{align} \label{eq:links}
A_n^{\rm I} &= \frac{\varphi(\nu)^2\, \He_{n-1}(\nu)^2}{n!\, Q(\nu)^2}, \\
A_n^{\rm R} &= \frac{\varphi(\nu)^2\, \He_{n-2}(\nu)^2}{n!\,
[\varphi(\nu) - \nu Q(\nu)]^2}, \quad \text{ for } n \ge 2,
\end{align}
with $\varphi$ the standard normal density, $Q$ its survival function, and $A_1^{\rm R} = Q(\nu)^2/[\varphi(\nu) - \nu Q(\nu)]^2$.

Since every $A_n \ge 0$, $h$ is an increasing function of $\rho$, the same at every separation. A break or knee in the field's spectrum therefore appears at the same scale in the echo pattern, for any link and any $\nu$, and the pattern moves with the field \cite{ivarsen_point-cloud_2024,ivarsen_deriving_2024,ivarsenExcursionsetStructureFactor2026}. Both links also have Hermite rank one, so at weak correlation, at separations approaching the outer scale, $h \simeq A_1 \rho$, and both preserve the field's slope \cite{taqquConvergenceIntegratedProcesses1979,dobrushinNoncentralLimitTheorems1979}. The index at strong correlation, the small-scale end, is where the link matters.

\subsection{The spectral index}
\label{sec:index}

Plasma irregularities at high-latitudes are strongly field-aligned \cite{hubaIonosphericTurbulenceInterchange1985,tsunodaHighlatitudeRegionIrregularities1988}, meaning that their dynamics live in the plane perpendicular to the geomagnetic field. In this plane ($d = 2$), we write the field's spectrum as $P(k) \propto k^{-\beta}$ and the echo pattern's as,
$|S - 1| \propto k^{-\beta_{\rm echo}}$. In this paper, figures show $k|S-1|$, whose log-log slope $1 - \beta_{\rm echo}$ equals the index of a one-dimensional cut through an isotropic field,
\begin{equation}
    k|S-1| \propto k^{1-\beta_\text{echo}},
\end{equation}
which is the quantity a satellite measures along its track \cite{ivarsenExcursionsetStructureFactor2026}. A slope of $\slopemeas$, typical of the radar, is $\beta = \bmeas$.

\begin{figure}
    \centering
    \includegraphics[width=\columnwidth]{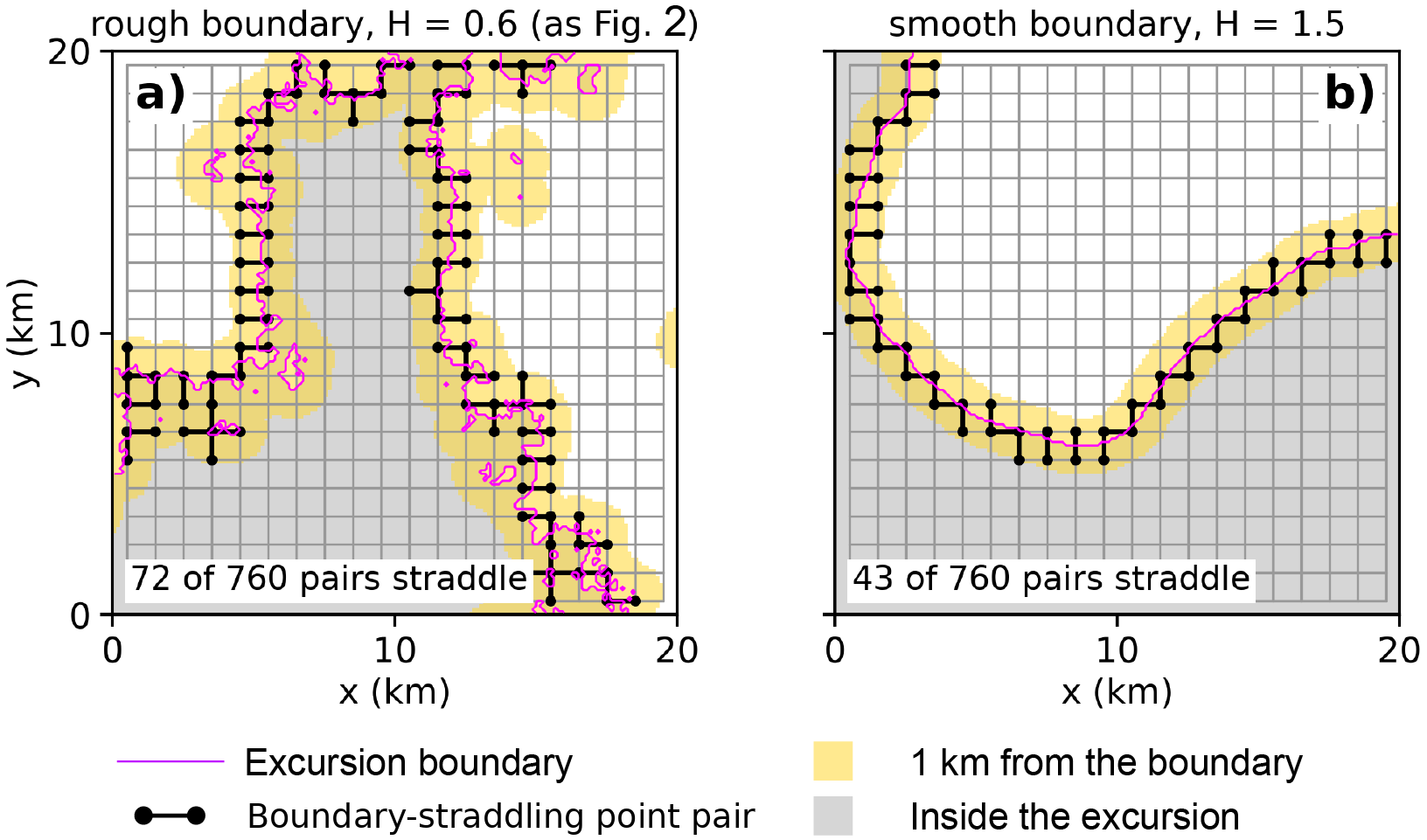}
    \caption{\label{fig:porod} The boundary of the excursion set and the pairs that straddle it. (a) A 20-km zoom of the excursion set $F > 1$ (grey) of a Gaussian field with the spectrum of Fig.~\ref{fig:mechanism} ($\mathcal{H} = 0.6$), on 0.125-km cells, with the points within $\epsilon = 1$~km of its boundary (amber) and every pair at separation $\epsilon$ between neighbouring points of a 1-km lattice (grey), those that straddle the boundary in black, 72 of 760. (b) The same for a smooth field ($\mathcal{H} = 1.5$) drawn from the same white noise, 43 of 760.}
\end{figure}

For $d < \beta < d + 2$ the field is continuous but rough, with Hurst exponent $\mathcal{H} = (\beta - d)/2$, here $\hurst$, and structure function $\varepsilon(r) \equiv 1 - \rho(r) \propto r^{\beta - d}$ well inside the outer scale: a field with this spectrum is the $d$-dimensional analogue of fractional Brownian motion, whose increments over a separation $r$ grow as $r^{\mathcal{H}}$ \cite{mandelbrotFractionalBrownianMotions1968,mandelbrot_stochastic_1975,adlerGeometryRandomFields2010}. The index of the echo pattern follows from how the echo density differs between two nearby points (Appendix~\ref{app:increment}). Take two points of the plane at separation $r$ and let $\delta = F_1 - F_2$ be
the difference of the field between them. It is Gaussian with mean square
$2\varepsilon$, where $\varepsilon = 1 - \rho(r)$ is the structure function of
the field, so a typical difference is of order $\sqrt{\varepsilon}$, small at
small separation. The pair straddles the threshold when $\nu$ falls between
$F_1$ and $F_2$ (Fig.~\ref{fig:porod}), which happens with probability
$\varphi(\nu)\langle|\delta|\rangle$, of order $\sqrt{\varepsilon}$: straddling
pairs are rarer than pairs inside the excursion set, but only by a square root.

The structure function of the echo density,
$\langle [g(F_1) - g(F_2)]^2 \rangle = 2 c_0^2 [h(1) - h(\rho)]$, adds up what
each kind of pair contributes. A pair inside the excursion set sees a smooth
function of the field, so it contributes $(g'\delta)^2$, of order
$\varepsilon$, as it would for any smooth link. A straddling pair has $g = 0$
on one side and, on the other, the link evaluated at an excess that is at most
$|\delta|$; for a link growing as $g = (F - \nu)_+^a$ it contributes
$|\delta|^{2a}$, of order $\varepsilon^{a}$, and with the probability of
straddling this makes $\varepsilon^{a + 1/2}$ in total:
\begin{align*}
  \text{pairs inside the set:} \qquad & (g'\delta)^2 \sim \varepsilon, \\
  \text{pairs across the boundary:} \qquad & \varphi(\nu)\langle|\delta|\rangle
  \times |\delta|^{2a} \sim \varepsilon^{a + 1/2}.
\end{align*}
At small separation the smaller power of $\varepsilon$ wins, so
$h(1) - h(\rho) \propto \varepsilon^{\min(1,\, a + 1/2)}$: the boundary sets the
small-scale correlation when the link rises more slowly than the square root
of the excess, and the interior sets it when the link rises faster. For the
abrupt onset, $a = 0$, the straddling pairs are all there is, and their term is
the square-root cusp of the arcsine law of clipped Gaussian
noise~\cite{vanvleckSpectrumClippedNoise1966}, which fixes the coefficient,
$h(1) - h(\rho) \simeq \varphi(\nu)\sqrt{\varepsilon/\pi}/Q(\nu)^2$
(Appendix~\ref{app:increment}). Since $\varepsilon \propto r^{\beta - d}$
inside the outer scale, and a structure function growing as $r^{\gamma}$ is a
spectrum falling as $k^{-(\gamma + d)}$,
\begin{equation} \label{eq:becho}
    \beta_{\rm echo} = d + \min\!\left(1,\, a + \tfrac{1}{2}\right)(\beta - d).
\end{equation}
For the ramp, $a = 1$, this is $\beta$; for the abrupt onset it is
$(\beta + d)/2$, Eq.~(\ref{eq:jump}) below.

Figure~\ref{fig:mechanism}b, c) shows the two cases along a cut through one realisation of such a field (the construction is given in the caption and in Appendix~\ref{app:numerics}). Under the ramp link the echo density rises from zero at the edge of the excursion set and follows the field inside it; the density is a smooth function of the field, and the echo pattern returns the field's index. Under the indicator link the density jumps at the edge and is flat inside; all of its small-scale variation sits on the boundary of the excursion set, a rough curve whose geometry is set by $\mathcal{H}$, and the echo pattern returns
\begin{equation} \label{eq:jump}
    \beta_{\rm echo} = \frac{\beta + d}{2} = \beta - \mathcal{H},
\end{equation}
shallower than the field by $\mathcal{H}$.

At this point, it is instructive to point out an interdisciplinary connection to condensed matter physics. Eq.~(\ref{eq:jump}) is the generalised Porod law of small-angle scattering~\cite{baleSmallAngleXRayScatteringInvestigation1984}, read in two dimensions. Under the abrupt onset the echo pattern is a two-phase medium, filled inside the excursion set and empty outside, with the level set $F = \nu$ as its boundary: the level-cut Gaussian medium of Refs.~\cite{berkScatteringPropertiesModel1987,teubnerLevelSurfacesGaussian1991}, read in two dimensions. In the physics of condensed matter, Porod's law says that at scales smaller than the patches, such a medium would scatter from the excursion boundary alone: two points closer together than the patches lie mostly both inside or both outside, and the correlation falls only through the pairs that straddle the boundary, one point on either side, and for a smooth boundary the fraction of pairs that do so grows in proportion to their separation. This gives an intensity falling as $k^{-(d+1)}$~\cite{baleSmallAngleXRayScatteringInvestigation1984}. The level set of a Gaussian field is rough. It is a fractal of dimension $D = d - \mathcal{H}$ for a field of Hurst exponent $\mathcal{H}$~\cite{mandelbrot_stochastic_1975,adlerGeometryRandomFields2010}, with more boundary at every smaller scale, so the fraction of straddling pairs grows only as the separation to the power $\mathcal{H}$, the rate at which the field itself changes. For a boundary of dimension $D$ the generalised Porod law gives
\begin{equation}
  S(k) \propto k^{-(2d - D)} = k^{-(d + \mathcal{H})},
  \label{eq:porod}
\end{equation}
which is Eq.~(\ref{eq:jump}), since $\beta = d + 2\mathcal{H}$: in two dimensions, with $\mathcal{H} = \hurst$, the boundary has dimension 1.4 and the spectrum falls as $k^{-2.6}$. The index of the abrupt onset is thus the index of the boundary of the excursion set, and the field enters this mapping only through the roughness of the set's boundary. A \textit{smooth} boundary ($\mathcal{H} \to 1$) would return Porod's $k^{-3}$; the flattening from the field's $\beta$ to $d + \mathcal{H}$ measures how far the level set is from smooth. Figure~\ref{fig:porod} illustrates this point by plotting boundary-straddling pairs in synthetic data. The continuous onset has no counterpart among level-cut media; its counterpart in signal processing is the biased half-wave linear rectifier, whose output correlation follows from Price's theorem~\cite{PriceUsefulTheoremNonlinear} (Appendix~\ref{app:numerics}).

Appendix~\ref{app:increment} derives the two foregoing, converging results for the echo pattern at any onset, from the Gaussian statistics alone, and taking into account that the FB instability will not trigger for the straddling points that are located outside the excursion set.

Returning to the matter at hand, we note that, at small separations, where Eq.~(\ref{eq:becho}) holds, any turbulent onset at least as smooth as the square root of the excess ($a \ge 1/2$) behaves as the ramp link. The plasma instability itself suggests on which side of this margin the physical onset lies. A mode at flow angle $\theta$ (between its wavevector and the electron drift $V_d$) and aspect angle $\alpha$ (its departure from perpendicularity to the geomagnetic field) grows when \cite{fejer_ionospheric_1980}, 
\begin{equation}
    V_d \cos\theta > (1 + \psi)\, C_s,
\end{equation} 
with $C_s$ the ion-acoustic speed and $\psi$, set by the electron and ion collision and gyro-frequencies, rising with the square of the aspect angle. Writing $V_d = V_{\rm th}(1 + \eta)$, with $V_{\rm th}$ the threshold speed at $\theta = \alpha = 0$, the unstable modes fill, to leading order in a small relative excess $\eta$, the ellipse (see, e.g., Ref.~\cite{hysellPolarizationEllipticRegion2006}),
\begin{equation} \label{eq:unstable}
    \tfrac{1}{2}\,\theta^2 + \kappa\, \alpha^2 < \eta,
\end{equation}
with $\kappa$ set by the same frequencies. Its semi-axes grow as $\eta^{1/2}$ and its area as $\eta$. The extent of the turbulence in aspect angle is observed directly: the intensity, phase velocity and altitude of high-latitude E-region echoes all vary with aspect angle \cite{fosterAspectAngleVariations1992}. Near the threshold the electron heating that raises $V_{\rm th}$ vanishes, so $\eta$ is linear in $F - \nu$, and a count of resolved echoes proportional to the area of the ellipse is the continuous onset itself, $a = 1$. A count over flow angle alone gives the margin, $a = 1/2$, and weighting the modes by growth rate raises $a$ further. At separations of 5.5 to 22~km, the band fitted to the data, $1 - \rho$ runs from 0.18 to 0.6 for the field of Fig.~\ref{fig:mechanism}, so the band lies far from the limit of Eq.~(\ref{eq:becho}), and there the margin falls short of the ramp: evaluated as in Fig.~\ref{fig:mechanism}d) at $\nu = 1$, it returns a slope of $-1.88$, against $-2.02$ for the ramp and $-1.53$ for the abrupt onset (Appendix~\ref{app:numerics}).

\begin{figure}[t]
  \includegraphics[width=\columnwidth]{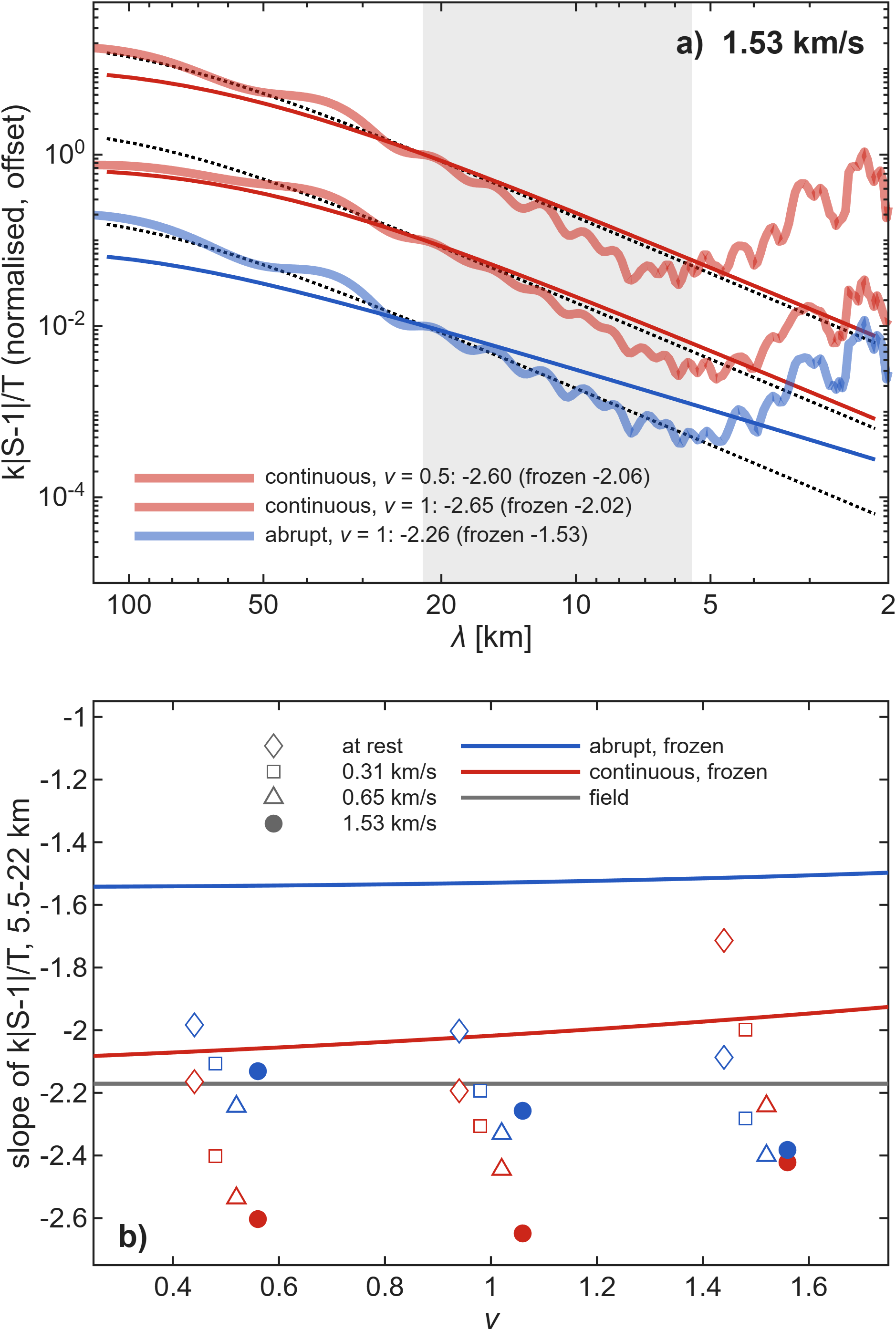}
  \caption{\label{fig:chain} Static 16-s point-clouds of moving, evolving fields through the radar's estimator, the fields' modes renewed at the measured persistence of the echo pattern (Appendix~\ref{app:chain}). (a) Composite $k|S-1|/T$ of synthetic echoes at 1.53~km/s (thick) against the frozen-field theory (thin) and the field (dotted), for a continuous onset at $\nu = 0.5$ and 1 and an abrupt onset at $\nu = 1$; normalised at 22~km and offset by decades; slopes over 5.5--22~km (shaded). (b) Slope over 5.5--22~km against the threshold level $\nu$: the field (grey), the two onsets for a frozen field (lines), and the static composites at rest (diamonds), 0.31~km/s (squares), 0.65~km/s (triangles) and 1.53~km/s (filled circles); red continuous, blue abrupt.}
\end{figure}

The argument rests on one premise: that the resolved echoes sample the unstable modes as a whole. At a given position the radar's Bragg condition selects a single wavevector, often at a large flow angle for a radar looking across the electrojet. If the echoes came only from that mode's linear growth, they would switch on abruptly, at a threshold raised by $1/\cos\theta$ that varies across the field of view. Echoes from flow angles outside the linearly unstable range are routinely observed and attributed to nonlinear transfer from the unstable modes \cite{sahr_auroral_1996,hamza_turbulent_1993,st.-mauriceNewNonlinearApproach2001}, which supports the premise. The aspect angle of the radar's wavevector, on the other hand, is fixed by the radar's geometry and the geomagnetic field. The threshold of the mode the radar observes rises steeply with aspect angle \cite{fejer_ionospheric_1980,dimantKineticTheoryThermal2026}. Modes at the edge of the unstable region are observed directly, as narrow spectra whose Doppler shift can approach the $\mathbf{E}\times\mathbf{B}$ drift \cite{st-mauriceNarrowWidthFarleyBuneman2023}. If nonlinear transfer spreads the turbulence in flow angle but not in aspect angle, the modes the radar sees fill only the flow-angle width of the ellipse of Eq.~(\ref{eq:unstable}) at the radar's own aspect angle, which is the margin $a = 1/2$, still on the continuous side. The threshold of the observed mode then varies across the field of view, which changes the amplitude of $S - 1$ more than the spectral index (Figs.~\ref{fig:threshold} and \ref{fig:chain}b). Most echoes, however, come from where the radar looks nearly perpendicular to the field: of the roughly 1.3 billion echoes \textsc{icebear} 3D has observed to date, 94\% lie where the radar's wavevector comes within $1^\circ$ of perpendicularity to the geomagnetic field, computed with the International Geomagnetic Reference Field (IGRF), which leaves out the tilt of field lines by strong field-aligned currents. The plasma physics therefore favours a continuous physical onset. The radar's detection cut, the other part of $g$ (Sec.~\ref{sec:cox}), lies outside this argument and may sharpen the measured link; Secs.~\ref{sec:sim} and \ref{sec:obs} show that the static data do not discriminate between the two onsets, even when sorted by the drift speed of the echo regions.

\begin{figure*}[t]
  \includegraphics[width=\textwidth]{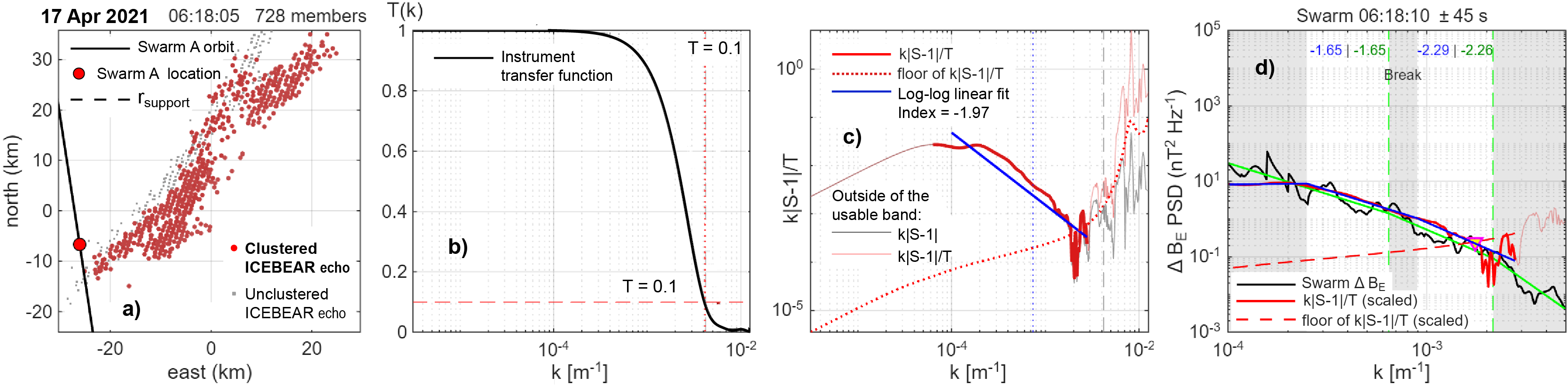}
  \caption{\label{fig:example} One echo region, 17 April 2021, 06:18:05~UT, 728 echoes. (a) Clustered (red) and unclustered (grey) \textsc{icebear} echoes, the Swarm~A track and the support radius. (b) The instrument transfer function $T(k)$. (c) $k|S-1|/T$ with its noise floor and a log-log fit over the usable band, slope $-1.97$. (d) The Swarm~A east magnetic perturbation spectrum ($\pm 45$~s) with the scaled radar spectrum and two-segment fits.}
\end{figure*}

Equations~(\ref{eq:becho}) and (\ref{eq:jump}) are limits at strong correlation; over a finite band the series (\ref{eq:corr}) must be evaluated in full. Figure~\ref{fig:mechanism}d) does so for a von K\'arm\'an field,
\begin{equation} \label{eq:vk}
    P(k) \propto (k^2 + k_0^2)^{-\beta/2},
\end{equation}
with $\beta = \bmeas$ and an outer wavelength $2\pi/k_0 = 128$~km, at $\nu = 1$ (Fig.~\ref{fig:threshold}b, e). The evaluation (Appendix~\ref{app:numerics}) takes $\rho(r)$ from Eq.~(\ref{eq:vk}), forms $h(\rho)$ exactly from the bivariate normal distribution, transforms it back to wavenumber, and fits a straight line to $\log k|S-1|$ against $\log k$ over 5.5--22~km, the band and the fitting convention applied to the data in Sec.~\ref{sec:obs}. Over that band, scales well inside the echo regions, the field's slope is $-2.17$, the continuous onset returns $-2.02$, and the abrupt onset $-1.53$. The continuous onset follows the field to within about 0.15 for $\nu \le 1$ and drifts shallower as the excursion set becomes rare (Fig.~\ref{fig:chain}b; Fig.~\ref{fig:threshold}f); the abrupt onset stays within 0.05 of $-1.53$ for $\nu \le 1.5$, close to its limit $1 - (\beta + d)/2 = -1.6$.

The level $\nu$ at which these evaluations are made deserves an explanation. The FB threshold $E_c$ (an electric field strength of around 20~mV/m) triggers the instability. $\nu$, on the other hand, is a property of the event, since Eq.~(\ref{eq:cox0})  standardises the field and $\nu$ marks where $E_c$ falls in the field's own distribution. $Q(\nu)$ is then the fraction of the envelope that is unstable, whatever the amplitude distribution $T$. For a Gaussian amplitude of mean $\mu$ and spread $\sigma$, $\nu=(E_c-\mu)/\sigma$: an electrojet whose typical field lies half a spread below threshold has $\nu=0.5$ and 31\% of its area unstable (Fig.~\ref{fig:threshold}a, d). The theory and the synthetic chain of Sec.~\ref{sec:sim} are therefore evaluated at $\nu=0.5$ and $1$, at which a third and a sixth of the echo structure's envelope are unstable (Fig.~\ref{fig:threshold}d, e).

\section{The static measurement}
\label{sec:meas}

\subsection{The structure factor of an echo cluster}

We use the \textsc{icebear} 3D \cite{huyghebaertICEBEARAlldigitalBistatic2019,galeschukVerificationCalibrationICEBEAR2021} level-2 product, in which each echo is located in three dimensions by multiple-frequency interferometry \cite{lozinskyICEBEAR3DLowElevation2022}. The echoes are converted to altitude-adjusted corrected geomagnetic (AACGM) coordinates \cite{bakerNewMagneticCoordinate1989,shepherd_altitude-adjusted_2014}, which label magnetic field lines, so that each echo is carried along its field line to a reference altitude of 105~km. At the kilometre scales considered here the field lines are close to equipotential, so echoes at different altitudes on one field line sample the same electric field. The resulting point-clouds lie on the 105-km surface, inclined by 8--13$^\circ$ to the plane perpendicular to the field over the radar's field of view, which lengthens meridional separations by at most 3\%. An error $\delta h$ in an echo's altitude, whether from the interferometric elevation or from refraction \cite{moorcroftReflectionRefractionTilted1989,hallSpatialRelationshipLarge1990}, displaces its mapped position by $\delta h \cot I \approx 0.2\,\delta h$, with $I$ the inclination of the field. The angle average below assumes statistical isotropy on that surface; the field-aligned anisotropy of the irregularities themselves \cite{sahr_auroral_1996} enters through the aspect-angle sensitivity, that is, through the envelope of Sec.~\ref{sec:cox}. The echoes are divided into non-overlapping 16-s windows and clustered in space within each window by DBSCAN \cite{ivarsen_point-cloud_2024}.

Within a cluster of $N$ echoes, the histogram of pairwise great-circle separations, $DD_b$ in bin $b$, is the basis of the estimate. The bins are 0.25~km wide below 25~km and widen progressively to 10~km at 1000~km; the smallest width sets the wavenumber ceiling. The angle-averaged structure factor, the isotropic periodogram of the point set, is \cite{bartlettSpectralAnalysisTwodimensional1964,hawatEstimatingStructureFactor2023},
\begin{align} \label{eq:est}
    S(k) & = 1 + (N - 1)\, H(k), \\ H(k) &= \sum_b p_b\, K_b(k),
\end{align}
with $p_b = DD_b / \sum_{b'} DD_{b'}$ the normalised pair histogram and $K_b$ the zeroth-order Bessel function $J_0(kr)$ averaged over bin $b$. The unity is the shot noise, and $(N-1)H$ the coherent term \cite{kostinskiSpatialDistributionCloud2000}; Figure~\ref{fig:example}c) shows this calculation in practice.

The position of each echo is uncertain within a range cell of $\delta_r = 1.5$~km, set by the radar's 10-$\mu$s code chips \cite{huyghebaertICEBEARAlldigitalBistatic2019} (the range gates are sampled every 0.75~km), and an azimuthal width of $0.1^\circ$, $\delta_a = R\,\delta\theta$, about 1.5~km at the cluster's median range $R$ \cite{huyghebaertICEBEARAlldigitalBistatic2019}. Modelling both as top-hat distributions gives the angle-averaged pair transfer function
\begin{equation} \label{eq:T}
    T(k) = \left\langle \mathrm{sinc}^2\!\left(\frac{k \delta_r \cos\theta}{2}\right) \mathrm{sinc}^2\!\left(\frac{k \delta_a \sin\theta}{2}\right) \right\rangle_\theta,
\end{equation}
with $\mathrm{sinc}\,x = x^{-1}\sin x$, and the measured structure is corrected as $|S - 1|/T$. Within a cluster $T$ is an isotropic approximation to an anisotropic quantity set by the radar's gain pattern; Figure~\ref{fig:example}b) shows a plot of Eq.~(\ref{eq:T}).

Each spectrum carries a noise floor, obtained by propagating Poisson fluctuations of the pair counts through the kernels,
\begin{equation} \label{eq:floor}
    \sigma_S(k) = (N - 1)\, \frac{\sqrt{\sum_b DD_b\, K_b(k)^2}}{\sum_b DD_b} .
\end{equation}
It carries only the Poisson part of the pair-count variance; correlated pairs raise the true variance by a factor of order unity \cite{hawatEstimatingStructureFactor2023}. A three-piece log-log linear fit to each spectrum identifies its low-wavenumber peak and its high-wavenumber noise cutoff, between which the spectrum is kept (Figure~\ref{fig:example}).

\subsection{Composites and conjunctions}

A composite over several clusters is the pair-weighted mean of $k|H(k)|/T(k)$, each cluster contributing only inside its own valid band, scaled by $\sum_c N_c(N_c - 1)/\sum_c N_c$ over the clusters $c$. A wavenumber is kept where at least half of the clusters cover it. The floor, Eq.~(\ref{eq:floor}), is composited in the same way, and since the composite pools the pair counts of independent clusters, its floor lies below that of any single cluster.

During conjunctions with the European Space Agency's Swarm satellites \cite{friis-christensenSwarmConstellationStudy2006} (altitude 450--500~km, inclination $87^\circ$), the 50-Hz magnetic residuals are rotated into the mean-field-aligned frame \cite{parkAlfvenWavesAuroral2017,ivarsenObservationalEvidenceRole2020}, and the power spectral density of the magnetic east residual, which captures the field-aligned current structure, is computed by a variant of Welch's method \cite{trobsImprovedSpectrumEstimation2006} in 90-s windows. The radar composite of a conjunction collects all windows and clusters within a minute of the satellite's pass; each candidate was then inspected, and passes whose separation in longitude or time ruled out a common structure were removed. Radar and satellite spectra are then fitted with three-piece log-log linear fits by shape-language modelling \cite{derrico_slm-shape_2009}, which places slopes and break points by constrained least squares.

The 150 conjunctions we have identified are all such conjunctions with an appreciable number of echoes, excluding those whose echo locations were noisy (an overall log-log slope above $-0.15$); Figure~\ref{fig:example}a) shows a particularly close conjunction occurring on 17 April 2021; the rest of that figure compares the various observations made during this conjunction, including the power spectrum of the eastward magnetic fluctuations (Figure~\ref{fig:example}d). We have not made an exhaustive search of conjunctions, but we have scrutinised more than half of the Swarm data collected after 2020. The conjunctions fall into three classes of radar spectrum: 55 that shallow at a scale near 7~km above the composite floor, 53 that shallow near or into the floor, and 42 that steepen.

\section{Static point-clouds of moving, turbulent fields}
\label{sec:sim}

The theory of Sec.~\ref{sec:theory} describes a frozen field. The radar accumulates echoes over 16~s, during which an echo region drifts and its internal structure evolves, and the static point-cloud superposes the excursion sets of that interval. Figure~\ref{fig:chain} models the average correlations such a cloud carries. Gaussian fields as in Fig.~\ref{fig:mechanism} ($\beta = \bmeas$, outer wavelength 128~km), each Fourier mode renewed in the moving frame with the empirical \textit{persistence} of the echo pattern, as measured in Ref.~\cite{ivarsenExcursionsetStructureFactor2026}, are carried with their echo region at speeds of 0, 0.31, 0.65 and 1.53~km/s (Appendix~\ref{app:chain}). Echoes are drawn at the data archive's median areal echo density (0.108 per km$^2$ per image) in a region the size of the median echo footprint (64.5~km), placed on the radar's range-azimuth lattice with slant ranges from the radar's geometry, three realisations of 256~s for each onset, level and speed. The echoes of each 16-s window form one cluster, and the estimator, transfer function and composite are those of Sec.~\ref{sec:meas}, without any correction for motion.

\begin{figure}
  \includegraphics[width=\columnwidth]{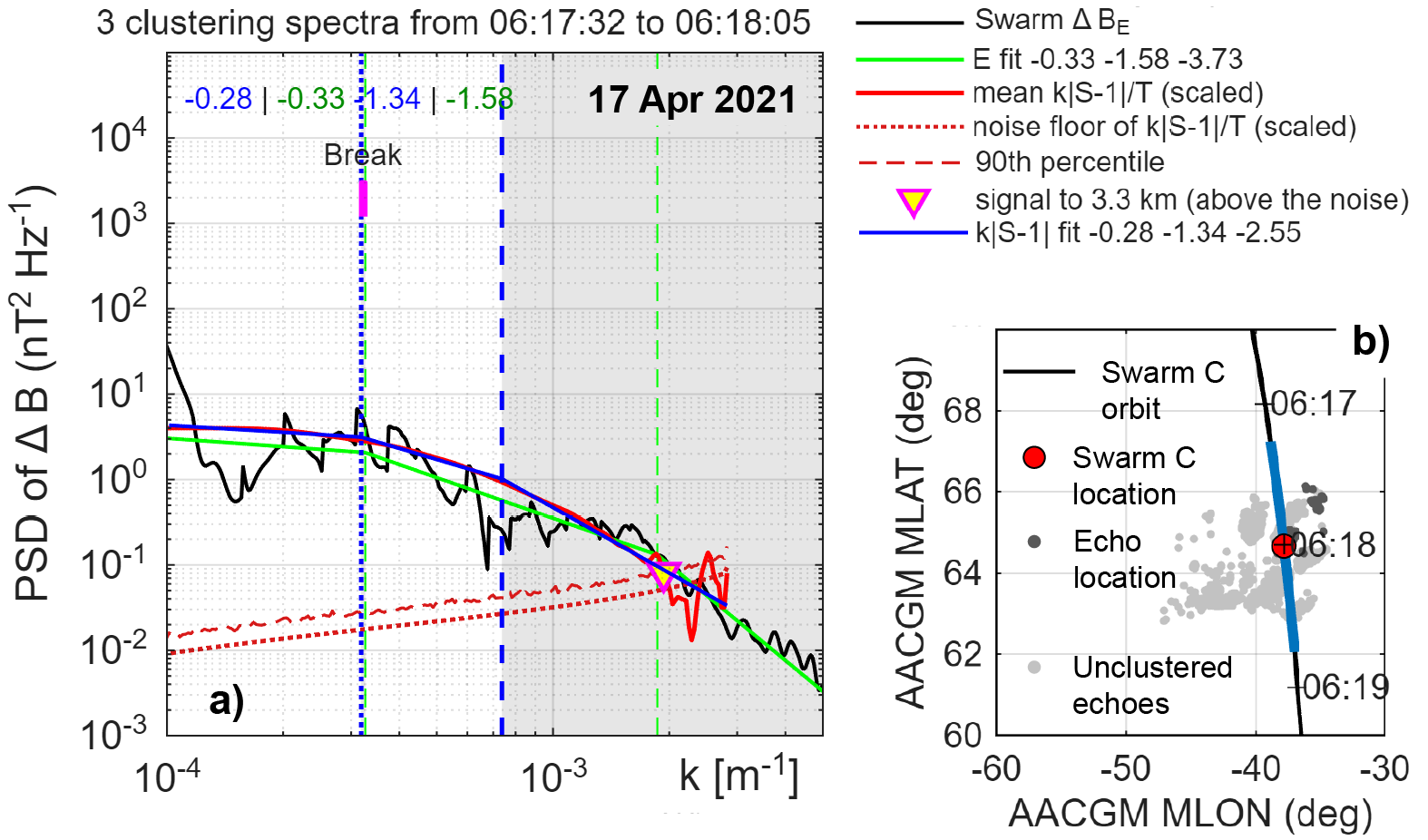}
  \caption{\label{fig:threeC} 17 April 2021, 06:17:32--06:18:05~UT. (a) The mean of three radar spectra against the Swarm~C magnetic perturbation spectrum; three-segment fits, radar $-0.28$, $-1.34$, $-2.55$, Swarm $-0.33$, $-1.58$, $-3.73$, with the break at the same scale; the radar signal reaches 3.3~km above the noise. (b) The Swarm~C track over the echoes.}
\end{figure}

Table~\ref{tab:chain} collects the slopes over 5.5--22~km that the static estimator returns in the four settings of the chain, beside the frozen-field values of Fig.~\ref{fig:mechanism}d. The static measurement of an evolving field steepens both onsets, the abrupt one by about 0.45 and the continuous one by 0.1--0.2, so that, at rest, their separation narrows from 0.5 to about 0.2 and the continuous onset lands within 0.02 of the field's $-2.17$. Motion within the window then steepens both further, and the continuous onset stays 0.1--0.5 steeper than the abrupt one at every speed for $\nu \le 1$. Single realisations spread over up to 0.6 about these composites (Fig.~\ref{fig:chainapp}e).

\begin{table}
\caption{\label{tab:chain} Slope of $k|S-1|/T$ over 5.5--22~km from the static processing chain (Appendix~\ref{app:chain}), as the composite of three realisations, for the continuous and abrupt onsets at $\nu=0.5$ and 1 (Fig.~\ref{fig:threshold}d, e), with the echo region at rest and drifting at the three speeds of Sec.~\ref{sec:sorted}. The first row is the frozen-field evaluation of Appendix~\ref{app:numerics} (Fig.~\ref{fig:mechanism}d), with no estimator; the field's own slope over the band is $-2.17$.}
\begin{tabular}{@{}lcccc@{}}
\toprule
 & \multicolumn{2}{c}{Continuous onset} & \multicolumn{2}{c}{Abrupt onset} \\
\cmidrule(lr){2-3} \cmidrule(lr){4-5}
Setting & $\nu=0.5$ & $\nu=1$ & $\nu=0.5$ & $\nu=1$ \\
\midrule
Frozen field            & $-2.06$ & $-2.02$ & $-1.54$ & $-1.53$ \\
Evolving, at rest       & $-2.16$ & $-2.19$ & $-1.98$ & $-2.00$ \\
Drifting at 0.31~km/s   & $-2.40$ & $-2.31$ & $-2.11$ & $-2.19$ \\
Drifting at 0.65~km/s   & $-2.54$ & $-2.44$ & $-2.24$ & $-2.33$ \\
Drifting at 1.53~km/s   & $-2.60$ & $-2.65$ & $-2.13$ & $-2.26$ \\
\bottomrule
\end{tabular}
\end{table}

\begin{figure*}
  \includegraphics[width=\textwidth]{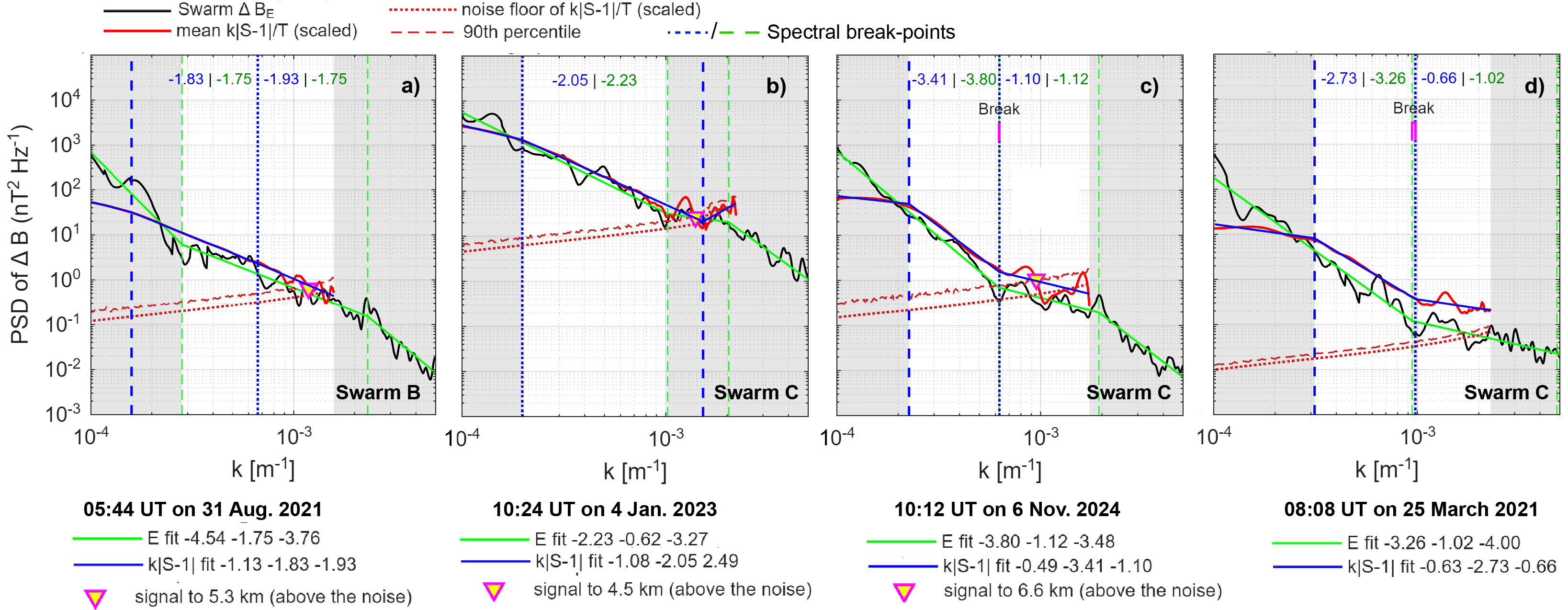}
  \caption{\label{fig:sequence} Composite radar spectra of four conjunctions against the satellite spectrum. Black, the east magnetic perturbation spectrum; red, the mean of the radar spectra $k|S-1|/T$ over the windows of the conjunction, scaled to the satellite spectrum; red dotted, the noise floor of the composite, scaled alike, and red dashed its 90th percentile. The magenta triangle marks the smallest scale at which the radar signal stands above the floor, 5.3, 4.5 and 6.6~km in (a)--(c); in (d) it stands above the floor over its whole range. Shading, the scales outside the range of the radar spectrum. Blue and green, three-segment fits to the radar and Swarm spectra, their breaks marked by vertical lines in the same colours and their slopes listed beneath each panel. The slopes compared are printed at the top, radar $|$ Swarm: in (a) and (b) those of the segments within the radar's range, in (c) and (d) those on either side of the break the two instruments share (magenta bar).}
\end{figure*}

The static index therefore carries the field's index, the onset and the motion together. A pattern travelling at 1~km/s moves 16~km in one window, comparable to the largest scales of the band, and the steepening it causes is of the same order as the abrupt onset's flattening. Slopes of $-2.1$ to $-2.3$, near the field's $-2.17$, arise from the continuous onset in structures at rest or moving slowly, and from the abrupt onset in moving structures (Table~\ref{tab:chain}). We do not correct the motion: the measurement is meant to rest on static windows and not on radar tracking. A recent paper \cite{ivarsenExcursionsetStructureFactor2026} measures the motion explicitly, through the dynamic structure factor in the frame moving with the pattern, and finds that structure at 5--10~km is renewed within about 5~s, so that, for fast-moving echo clusters, rigid translation over a 16-s window is expected to fail at precisely the scales used here. Relative to the field, the continuous onset's error is that of the motion (Table~\ref{tab:chain}): it vanishes at rest and grows with speed, and so it is smallest in slowly moving structures. At 11--16~km the steepening is complete by 0.65~km/s, where a structure drifts about 10~km in one 16-s window (Table~\ref{tab:onset_speed}); over the whole band it keeps growing to 1.53~km/s (Appendix~\ref{app:chain}). The static estimator does not use the speed of each structure, and so this error is \textit{described}, and not corrected. The speed can nevertheless be measured separately, by tracking the echo regions \cite{ivarsen_point-cloud_2024}, and used to sort the static measurements, as Sec.~\ref{sec:obs} does for the conjunctions. The above notwithstanding, we demonstrate that the spectral index of the static structure factor recovers the field's index in statistical aggregates.

\section{Observations}
\label{sec:obs}

\subsection{Case studies and class composites}

Figure~\ref{fig:example} (already introduced in Sec.~\ref{sec:meas}) shows the measurement on one echo region, from the echo positions to the transfer-corrected spectrum, beside the magnetic perturbation spectrum of the Swarm~A satellite that crossed it. Figure~\ref{fig:threeC} shows the corresponding observations made by Swarm~C just before those of Figure~\ref{fig:example}, now displaying the composite spectrum from three clusters, demonstrating spectra that happen to agree both in spectral index and break-point locations. The noise floor is appreciably lower than the observed signal.

Figure~\ref{fig:sequence} shows four conjunctions in which the composite radar spectrum follows the satellite spectrum. In (a) and (b) the two fall together over the radar's range, within 0.2 in slope, and the radar signal stands above its floor to 5.3 and 4.5~km. In (c) and (d) both spectra fall steeply, at $-3.4$ against $-3.8$ and $-2.7$ against $-3.3$, and turn at the same scale, about 10 and 6.5~km, onto a plateau, a power injection, at $-1.1$ against $-1.1$ and $-0.7$ against $-1.0$; the radar resolves the plateau above its floor, in (d) over its whole range. In (b) the satellite's plateau, between about 6 and 3~km, lies at the scales where the radar reaches its floor. In the model a flat part of the field's spectrum appears as a flat part of $S-1$, which the radar returns where the composite stands above the floor of Sec.~\ref{sec:meas} and loses where it does not, the floor being built from the echoes' own pair histogram; whether the radar's fluctuations carry that injected power below the noise floor is an open question.

In some conjunctions the radar- and satellite spectra share their breaks and slopes closely. However, in others they differ, and a scatter plot of single-conjunction indices over a fixed band correlates only weakly. Each instrument samples a turbulent plasma under its own circumstances: the radar a two-dimensional region, the satellite a one-dimensional cut over about a minute, and the medium changes between and within them.

\begin{figure*}[t]
  \centering
  \includegraphics[width=\textwidth]{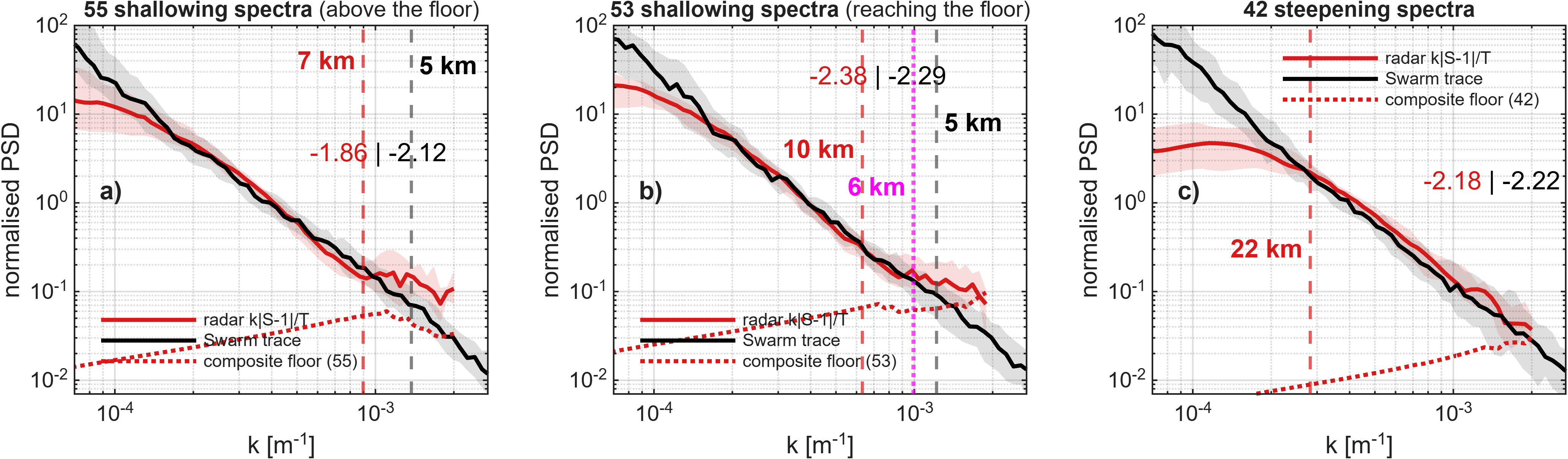}
  \caption{\label{fig:population} Composites over 150 conjunctions selected for simultaneous coverage, in three classes, radar $k|S-1|/T$ (red) and Swarm (black). (a) Shallowing above the noise floor, $n = 55$, knee 7.0~km: slopes $-1.86$ and $-2.12$. (b) Shallowing to the floor, $n = 53$, knee 9.9~km: $-2.38$ and $-2.29$. (c) Steepening, $n = 42$, knee 22.2~km: $-2.18$ and $-2.22$.}
\end{figure*}

The composites in Fig.~\ref{fig:population} average that variation out. In the class that reaches the floor and in the steepening class the radar and Swarm slopes agree within 0.1 ($-2.38$ against $-2.29$, $-2.18$ against $-2.22$); in the class that shallows above the floor the radar is shallower, $-1.86$ against $-2.12$. Figure~\ref{fig:chain} shows how such agreement arises within the static measurement: from the continuous onset in slowly moving structures, or from the abrupt onset in structures moving at 1--1.5~km/s. Sorted by echo cluster drift speed (Sec.~\ref{sec:sorted}), the agreement at every scale is found in the slowly drifting structures. The composites therefore agree with the mapping within the error the static method carries, but do not by themselves select the onset; the theory and the plasma physics favour the continuous one (Secs.~\ref{sec:sf} and \ref{sec:index}). In the two shallowing classes the radar knee (7.0 and 9.9~km) marks where the composite approaches its noise floor, Eq.~(\ref{eq:floor}), and the index is read above it. Below the floor the individual radar spectra still fluctuate, and in case studies those fluctuations coincide with small-scale structure in the field-aligned currents (Fig.~\ref{fig:sequence}b). Since the floor is built from the echoes' own pair histogram, it shares the excursion-set geometry of $S$, and a geophysical origin for the fluctuations below it is possible; we leave the question open.

\subsection{The data sorted by drift speed}
\label{sec:sorted}

\begin{figure*}[t]
  \includegraphics[width=\textwidth]{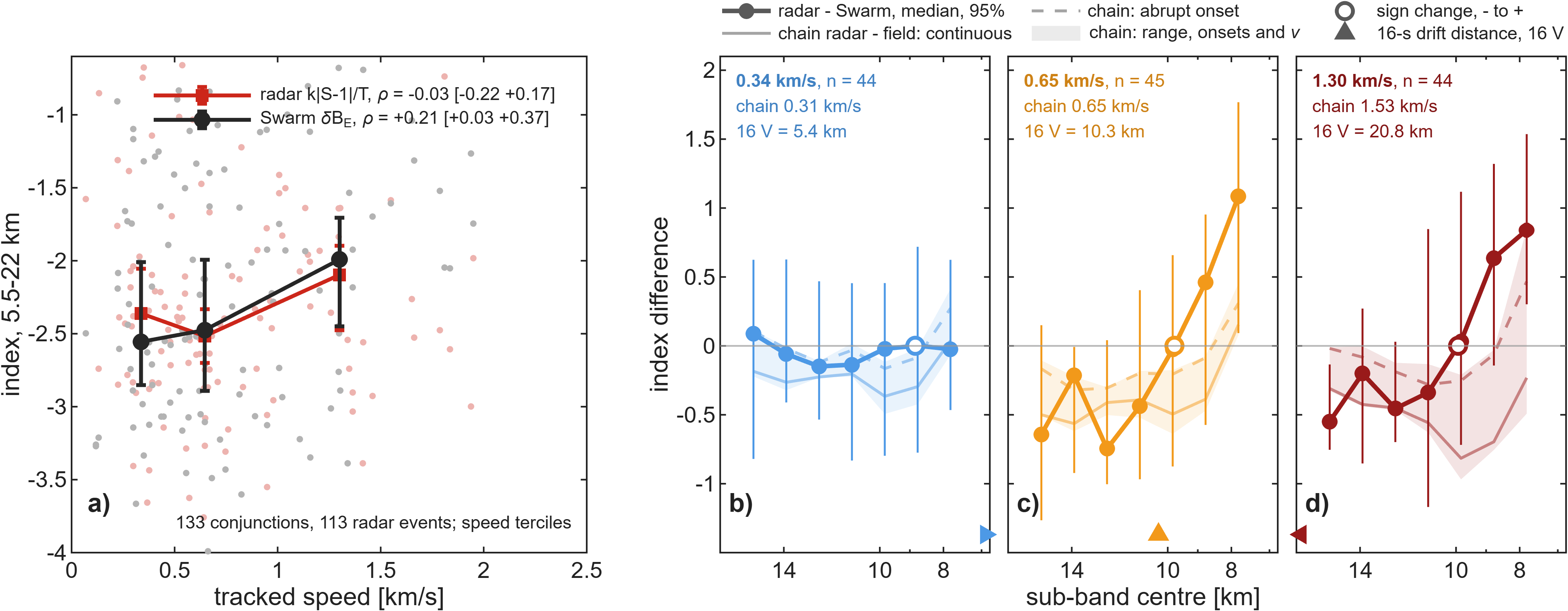}
  \caption{\label{fig:speed} Radar and Swarm spectral indices of 133 conjunctions sorted by the drift speed of their echo regions (median speed of the tracked echo regions over the conjunction's 16-s windows, weighted by echo count). (a) Index over 5.5--22~km of the radar composite $k|S-1|/T$ (red) and of the Swarm east magnetic perturbation (black), each the weighted mean of slopes over 0.3-decade sub-bands, with weights common to both instruments; dots, single conjunctions; symbols, medians in three speed bins of equal count (terciles), with 95\% intervals from resampling the 113 radar events; $\rho$, Spearman rank correlation with speed over all conjunctions. Panels (b)--(d) show the radar minus Swarm index per wavenumber interval, one speed bin per panel, as medians with 95\% intervals as in (a). Open circles denote the change of sign from negative to positive; triangles denote the distance $16V$ an echo region drifts in one 16-s window at the bin's median speed (arrows where that scale lies beyond the axis). Thin lines and shading, radar minus field index of the static chain (Appendix~\ref{app:chain}) at 0.31, 0.65 and 1.53~km/s: solid shows the continuous onset and dashed the abrupt onset, each the mean of the thresholds $\nu = 0.5$ and 1. Shading shows the range of the four runs (two onsets, two thresholds). The chain differs by 0.1--0.3 between adjacent sub-bands from realisation to realisation, and compares with the data where the Swarm index stands for the field's.}
\end{figure*}

The class composites in Figure~\ref{fig:population} do not say in which structures the agreement holds, as confounding effects are averaged out. To elucidate the mechanisms at play, we measure one index per instrument and conjunction and sort the 150 conjunctions by the drift speed of their echo regions, into three speed bins that each hold a third of the conjunctions (Fig.~\ref{fig:speed}, Table~\ref{tab:onset_speed}). The radar composite $k|S-1|/T$ and the Swarm east perturbation spectrum are averaged in $\log_{10}$ on bins of 1/20 decade over 5.5--22~km; a radar bin is used where it lies inside the conjunction's valid band, is covered by at least half of the conjunction's windows, so that it rests on an adequate sample of echo pairs, and stands above the composite's noise level. To discern the scale-dependent response in our binning scheme, we fit spectral indices in seven sub-bands in wavenumber, 0.3 decade wide, stepped by 0.05 decade (centre wavelengths 15.6 to 7.8~km). Spectral indices are fitted to both spectra on the bins valid for both, and the difference of the two slopes is taken conjunction by conjunction. The index over the whole band is the mean of the sub-band slopes weighted by $1/(\sigma_R^2 + \sigma_S^2)$, with $\sigma_R$ and $\sigma_S$ the slope errors of the radar and Swarm fits, so that both instruments average the same scales. The speed is the median drift speed of the echo regions over the conjunction's 16-s windows, weighted by echo count, from tracking the regions through the field of view \cite{ivarsen_point-cloud_2024}; we note that radar tracking labels the conjunctions and does not enter the static estimate. Of the 150 conjunctions, 133 carry both an index and a speed. They form 113 radar events, since passes of different satellites over the same echoes share the radar composite.

The radar index over the band does not trend with speed (Fig.~\ref{fig:speed}a; Spearman $\rho = -0.03$ [$-0.22$, $+0.17$], with brackets denoting 95 percent confidence intervals here and below), while the Swarm index shallows ($\rho = +0.21$ [$+0.03$, $+0.37$]; medians over the speed bins $-2.56$, $-2.48$ and $-1.99$, against $-2.36$, $-2.52$ and $-2.10$ for the radar). Since the medium itself varies with speed in the satellite data, the difference between the instruments will elucidate the radar response. In the slowest speed bin (below 0.52~km/s, median 0.34~km/s) the difference lies \textit{within 0.2 of zero} in every sub-band (Fig.~\ref{fig:speed}b): $-0.06$ [$-0.51$, $+0.48$] averaged over 11--16~km and $-0.01$ [$-0.62$, $+0.61$] over 8--9~km.

In the two faster speed bins (medians 0.65 and 1.30~km/s) the radar is steeper than Swarm at 11--16~km, by $-0.51$ [$-0.94$, $+0.01$] and $-0.39$ [$-0.78$, $+0.09$], and shallower at 8--9~km, by $+0.77$ and $+0.74$, the sign changing near 10~km in both (Fig.~\ref{fig:speed}c,d).

The flat radar index is what the model expects if the field shallows with speed as the Swarm index does, since smearing steepens the radar index and counteracts the shallowing. From the slowest speed bin to the two faster ones, the steepening by motion grows by about 0.15 (Appendix~\ref{app:chain}) and offsets, in the radar, the shallowing of the field. Adding the change of the Swarm index and the change of the processing chain's steepening to the slowest bin's radar index predicts the faster bins' radar index within about 0.15, the dip in the middle bin included (Table~\ref{tab:bookkeeping}). The residuals, $-0.10$ [$-0.87$, $+0.52$] and $-0.14$ [$-0.78$, $+0.56$], lie well inside their 95\% intervals, and so the foregoing demonstrates consistency: the radar index over speed needs nothing beyond the field and the motion error.

The static chain of Sec.~\ref{sec:sim}, run at speeds near the median of each speed bin and fitted on the same sub-bands (Appendix~\ref{app:chain}), predicts the radar-minus-field difference (Table~\ref{tab:onset_speed}). At scale-sizes of 11--16~km, motion tends to steepen the continuous onset at all three speeds considered, and, taking the Swarm index to stand for the field's index, the data bear this out. The abrupt onset also lies within the data's intervals (Table~\ref{tab:onset_speed}), and so sorting by speed does not discriminate between the two onsets.

\begin{table}[b]
\caption{\label{tab:onset_speed}Radar minus Swarm spectral index by drift speed of the echo region, beside the radar minus field index that the static chain predicts at a speed near the median of each speed bin. Indices are slopes of the radar $k|S-1|/T$ and of the Swarm $\delta B_E$ spectrum over 0.3-decade sub-bands (wavenumber intervals), fitted with common weights, and averaged over the sub-bands centred at 15.6, 13.9, 12.4 and 11.0~km (11--16~km) and at 8.8 and 7.8~km (8--9~km). Conjunction numbers correspond to medians over a speed bin; their 95\% intervals are given in the text and Fig.~\ref{fig:speed}. The processing chain numbers correspond to the composite ($\beta = \bmeas$, outer wavelength 128~km) binned and fitted as the data, minus the field, as the mean of the thresholds $\nu = 0.5$ and 1, which differ by up to 0.4 (Appendix~\ref{app:chain}).}
\begin{tabular}{@{}lccc@{}}
\toprule
 & Speed & \multicolumn{2}{c}{Index difference} \\
\cmidrule(lr){3-4}
 & (km/s) & 11--16~km & 8--9~km \\
\midrule
Slow bin ($n = 44$) & 0.34 & $-0.06$ & $-0.01$ \\
\quad chain, continuous & 0.31 & $-0.22$ & $-0.13$ \\
\quad chain, abrupt & 0.31 & $-0.02$ & $+0.09$ \\
\addlinespace
Middle bin ($n = 45$) & 0.65 & $-0.51$ & $+0.77$ \\
\quad chain, continuous & 0.65 & $-0.47$ & $-0.12$ \\
\quad chain, abrupt & 0.65 & $-0.25$ & $+0.11$ \\
\addlinespace
Fast bin ($n = 44$) & 1.30 & $-0.39$ & $+0.74$ \\
\quad chain, continuous & 1.53 & $-0.44$ & $-0.46$ \\
\quad chain, abrupt & 1.53 & $-0.14$ & $+0.20$ \\
\addlinespace
Chain at rest, continuous & 0 & $+0.01$ & $-0.01$ \\
Chain at rest, abrupt & 0 & $+0.17$ & $+0.24$ \\
\bottomrule
\end{tabular}
\end{table}

\begin{table}[b]
\caption{\label{tab:bookkeeping}The radar index over the scale-interval 5.5--22~km, sorted by echo cluster drift speed, against a prediction from the field and the motion error. Swarm and radar observed: medians over each speed bin (Fig.~\ref{fig:speed}a). Steepening: the change of the static chain's slope from 0.31~km/s, at 0.65 and 1.53~km/s, as the mean of both onsets and $\nu = 0.5$ and 1 (Appendix~\ref{app:chain}). Radar predicted: the slowest bin's radar index plus the change of the Swarm index plus the steepening.}
\begin{tabular}{@{}lccccc@{}}
\toprule
 & Speed & Swarm & Steepening & \multicolumn{2}{c}{Radar} \\
\cmidrule(lr){5-6}
 & (km/s) & & & predicted & observed \\
\midrule
Slow bin & 0.34 & $-2.56$ & $0$ & --- & $-2.36$ \\
Middle bin & 0.65 & $-2.48$ & $-0.14$ & $-2.42$ & $-2.52$ \\
Fast bin & 1.30 & $-1.99$ & $-0.16$ & $-1.95$ & $-2.10$ \\
\bottomrule
\end{tabular}
\end{table}

The processing chain does not produce the positive difference at 8--9~km in the faster conjunctions (Table~\ref{tab:onset_speed}). Nor does the noise level: at 7.5--9.5~km the radar composites of the two faster speed bins stand a median 3.8 and 3.5 times above their noise level, against 2.6 in the slowest bin. We note that this difference changes sign near 10~km whatever the distance an echo region drifts in one window (5.4, 10.3 and 20.8~km in the three speed bins); we report this scale as an observation that may conceivably pertain to the electrodynamics of the region.

Single conjunctions scatter widely, with an interquartile range of the difference of 1.3 to 3.4 per sub-band, from the noise of single-pass satellite spectra fitted over 0.3 decade, and from the two instruments sampling different, and variable, parcels of plasma. Adjacent sub-bands share most of their bins (correlation 0.83 to 0.85), so each panel of Fig.~\ref{fig:speed}b--d holds about two independent measurements, at 11--16 and at 8--9~km, and the medians are resolved to about $\pm 0.5$. Within that resolution, the speed bins specify the circumstances of the measurement. In echo regions drifting slower than about 0.5~km/s, the radar and Swarm indices agree in aggregate, similarly at every scale fitted, and the chain places the static radar index within about 0.2 of the field for either onset (Table~\ref{tab:onset_speed}): this is where the motion error is smallest. In faster regions both instruments change: the Swarm index shallows, the radar steepens relative to it above 10~km by about the predicted error, and the radar index alone stays nearly flat because the two changes offset.

\section{Discussion}

The magnetic perturbation measured by Swarm is the signature of field-aligned currents \cite{rotherCHAMPObservationIntense2007}, not of the electric field directly. The two are closely coupled through the ionosphere's conductance: where the conductance varies slowly across a structure, $\delta B$ and $\delta E$ are proportional \cite{rotherCHAMPObservationIntense2007,luhr_field-aligned_2015,parkAlfvenWavesAuroral2017}; conjunction studies and statistical studies alike have repeatedly found field-aligned current fluctuations correlated with electric fields and density (see, e.g., Ref.~\cite{laundalMagneticEffectsPlasma2019}). The satellite spectra are therefore, to leading order, an independent estimate of the field's index. That premise is best met in slowly drifting echo structures. In faster ones the Swarm index shallows, while the radar index stays nearly flat (Fig.~\ref{fig:speed}a); together they are consistent with a field that is itself shallower in fast-drifting structures, with its shallowing being offset in the radar by the motion error (Table~\ref{tab:bookkeeping}). A field whose index stays flat with speed, while only the Swarm index changes, is also allowed at the present margins (Appendix~\ref{app:chain}). A departure of the currents from the field, for instance through the part of the field-aligned current carried by conductance gradients in precipitating arcs \cite{fujii_reformulation_2011,fujii_application_2012}, $\mathbf{E} \cdot \nabla \Sigma_P$, where $\delta B$ and $\delta E$ need no longer be proportional, is not excluded at these margins.

A static point-cloud of a moving, turbulent cloud thus measures an average correlation in which the field, the onset at the threshold and the motion within the window all enter. We have modelled that average and measured it in radar data. For a frozen field the continuous onset of the turbulence returns the field's index within about 0.15; for a field that evolves with the measured persistence, the 16-s accumulation returns it at rest and steepens it by 0.1 to 0.5 when the structure moves (Table~\ref{tab:chain}). These errors are of the size of the variation between conjunctions, and they are why the mapping holds for statistical aggregates rather than case by case. Sorting by radar cluster speed shows this error in the data, and the bookkeeping of Table~\ref{tab:bookkeeping} accounts for both instruments within margins of about $\pm 0.8$, demonstrating consistency. The defined circumstances of the measurement are slowly drifting echo regions, below about 0.5~km/s, where the error is smallest; the speed that defines them is measured separately, by tracking, without entering the static estimate.

Beyond the drift speed, the static index depends on the onset of the turbulence. The continuous onset of Sec.~\ref{sec:index} assumes that the number of resolved echoes tracks the number of unstable modes. Because the waves saturate and their phase speed is held near the heated ion-acoustic speed (Sec.~\ref{sec:cox}), the excess of the driver above threshold should then appear in the echo count rather than in the Doppler speed or the power of individual echoes, as long as the unstable fraction of an individually sampled volume  stays below unity. 

\section{Conclusion}

We have modelled coherent radar echoes as a Cox process driven by the auroral electric field and derived the static structure factor that such a process presents to a point-target imaging radar. That structure factor is a power series in the field's autocorrelation, so the echo positions carry the correlations of the field at every scale, and their spectral index matches that of the field when the echo density rises continuously from the threshold, and is shallower by the Hurst exponent when the plasma turbulence populates the observational volume abruptly. We quantify the correlations present in the radar echo point-clouds and compare them with those of synthetic echoes drawn from the same Cox process, evolving and drifting as the data do, and passed through the radar processing chain's window and estimator. This enables us to identify the measurement constraints on the radar that allow a direct comparison with the magnetic signature of field-aligned currents measured by Swarm. Direct comparisons show that the instruments tend to match when the echo regions drift slower than about 0.5~km/s.

We have discussed at length whether the turbulent regions populate abruptly or appear gradually from the instability threshold, a topic that affects the spectral shapes that we compare. While we believe the Farley-Buneman turbulence literature favours a gradual onset, we cannot discriminate between the two onsets in the data, and so a natural next step is to evaluate the manner in which FB turbulence proliferates, e.g., through hybrid kinetic fluid simulations \cite{oppenheimFirstKinetic3D2026}.


By design, our measurement uses static windows to probe the point-clouds. Separately, the motion of radar echo clusters through the field-of-view can be \textit{tracked} \cite{ivarsen_point-cloud_2024}, which would account for the apparent motion of the structures on timescales shorter than 16~s.  The discrepancy in the small-scale correlations introduced by the motion of the echo regions can be addressed by considering the \textit{dynamic structure factor} in the frame moving with the echo pattern \cite{ivarsenExcursionsetStructureFactor2026}, a method to which the present paper presents a complementary and theoretical treatment. 

Our results show spectral index values that are, on average, consistent with expectations from Swarm. This is the case for every available scale where the echo regions drift slowly, which is also where the model predicts its smallest error. We therefore conclude that the correlations within coherent echo point-clouds show a statistical tendency to match those of the driving field, and we thereby provide a theoretical and empirical foundation for recent studies that make similar inferences  \cite{ivarsenDistributionSmallScaleIrregularities2023,ivarsenMeasuringSmallscalePlasma2023,ivarsen_turbulence_2024-1}. Inverting the link $g$ would then allow for \textit{inference modelling} \cite{jensenReviewInhomogeneousMarkov2001,goncalvesExactBayesianInference2023,waagepetersenTwoStepEstimationInhomogeneous2009} of the small-scale variability of the auroral electric field, a possible future avenue for space weather prediction.


\section*{Acknowledgements}
This work is supported by the European Space Agency (ESA) grant no. 1000012348. We also acknowledge the support of the Canadian Space Agency (CSA) [20SUGOICEB], the Canada Foundation for Innovation (CFI) John R. Evans Leaders Fund [32117], the Natural Sciences and Engineering Research Council of Canada (NSERC), the Discovery grants program [RGPIN-2025-04351], the Digital Research Alliance of Canada [RRG-4802]. 
MFI is grateful to K. Chau and O Nestande for stimulating discussions. 
Anthropic's Claude Fable 5.1, Opus 5.5, and Google Scholar Labs were used to assist research and coding in \textsc{matlab}, at the sole responsibility of the authors.

\section*{Data availability}
\textsc{icebear} 3D echo data for 2020 and 2021 are published with DOI \url{10.5281/zenodo.7509022}.
Data from the European Space Agency's Swarm mission are available at \url{https://swarm-diss.eo.esa.int}. \textsc{matlab} code that performs the present analysis is published with DOI \url{10.5281/zenodo.20810817}.


\appendix

\section{The links' Hermite coefficients}
\label{app:hermite}

Section~\ref{sec:theory} writes the pair correlation of the echoes as a power series in the field correlation $\rho$, Eq.~(\ref{eq:corr}), whose coefficients $A_n$ depend on the link $g$ alone. This appendix derives those coefficients for the two links of the paper, the indicator and the ramp, and reads the index rule off their decay.

\paragraph{The expansion.} The Hermite polynomials $\He_n$ are the orthogonal polynomials of the standard normal distribution. This means that, for $F$ standard normal, $\E[\He_m(F)\,\He_n(F)]$ equals $n!$ when $m = n$ and zero otherwise. Any link of finite variance can therefore be expanded in them,
\begin{equation} \label{eq:hermite_expansion}
    g(F) = \sum_{n \ge 0} \frac{c_n}{n!}\, \He_n(F), \quad c_n = \E[g(F)\, \He_n(F)],
\end{equation}
and $c_0 = \E[g]$ is the mean of the link. Now take two points whose field values $F_1$ and $F_2$ are jointly Gaussian with correlation $\rho$. Mehler's formula says that the Hermite polynomials of the two points are correlated only order by order,
\begin{equation}
    \E[\He_m(F_1)\, \He_n(F_2)] = n!\, \rho^n \text{ for } m = n,
\end{equation}
and 0 otherwise. Inserting the expansion of $g$ at both points leaves one sum,
\begin{equation} \label{eq:mehler}
    \E[g(F_1)\, g(F_2)] = \sum_{n \ge 0} \frac{c_n^2}{n!}\, \rho^n .
\end{equation}
Dividing by $c_0^2$ and subtracting one gives Eq.~(\ref{eq:corr}), with $A_n = c_n^2/(n!\, c_0^2)$. The field enters only through $\rho$, and the link only through its projections $c_n$.

\paragraph{The indicator.} Both links are handled by one identity, which follows from the recurrence of the Hermite polynomials and from $\varphi'(F) = -F\varphi(F)$:
\begin{equation} \label{eq:hermite_identity}
    \He_n(F)\, \varphi(F) = -\frac{\dd}{\dd F}\big[\He_{n-1}(F)\, \varphi(F)\big] \qquad (n \ge 1).
\end{equation}
For the indicator, $g = \mathbb{1}(F > \nu)$, the projection is the integral of $\He_n\varphi$ over the tail $F > \nu$. By the identity the integrand is a derivative, so the integral is the value of $\He_{n-1}\varphi$ at the lower limit,
\begin{equation} \label{eq:cI}
    c_n^{\rm I} = \int_\nu^\infty \He_n(F)\, \varphi(F)\, \dd F = \varphi(\nu)\, \He_{n-1}(\nu),
\end{equation}
for $n \ge 1$, and $c_0^{\rm I} = Q(\nu)$, the unstable fraction.


\paragraph{The ramp.} For the ramp, $g = (F - \nu)_+$, the projection carries one more factor,
\begin{equation}
    c_n^{\rm R} = \int_\nu^\infty (F - \nu)\, \He_n(F)\, \varphi(F)\, \dd F .
\end{equation}
Integrate by parts with the identity. The boundary term vanishes, since $F - \nu$ is zero at the lower limit and $\varphi$ at the upper, and the derivative of $F - \nu$ is one, so what remains is the indicator's integral one order lower,
\begin{equation} \label{eq:cR}
    c_n^{\rm R} = \int_\nu^\infty \He_{n-1}(F)\, \varphi(F)\, \dd F = c_{n-1}^{\rm I} \qquad (n \ge 1).
\end{equation}
Hence $c_n^{\rm R} = \varphi(\nu)\, \He_{n-2}(\nu)$ for $n \ge 2$ and $c_1^{\rm R} = Q(\nu)$, while the mean is $c_0^{\rm R} = \varphi(\nu) - \nu Q(\nu)$. Squaring the projections and dividing by $n!\, c_0^2$ gives Eq.~(\ref{eq:links}).

The shift by one order is Price's theorem \cite{PriceUsefulTheoremNonlinear} in coefficient form. Differentiating Eq.~(\ref{eq:mehler}) with respect to $\rho$ lowers every power by one, and the derivative of the ramp is the indicator. In other words, the derivative of the ramp's pair correlation with respect to $\rho$ is the indicator's pair correlation, and the ramp's is the integral of the indicator's over $\rho$.

\paragraph{The decay of the coefficients.} The index at small separation is decided by how fast the $A_n$ fall. For fixed $\nu$ and large $n$ the squared Hermite polynomial oscillates about a power law,
\begin{equation}
    \frac{\He_n(\nu)^2}{n!} \sim n^{-1/2} \quad \text{on average}.
\end{equation}
The indicator's $A_n$ carry $\He_{n-1}^2/n!$, one more factor of $1/n$ than this, and fall as $n^{-3/2}$. The ramp's carry $\He_{n-2}^2/n!$ and fall as $n^{-5/2}$. Each power of $(F - \nu)$ in the link shifts the projections by one order and adds a factor $1/n$, and a link $(F - \nu)_+^a$ gives $A_n \sim n^{-(a + 3/2)}$.

The slope of $h$ at zero separation, where $\rho \to 1$, is the sum
\begin{equation}
    h'(1) = \sum_{n \ge 1} n\, A_n .
\end{equation}
For the indicator the terms fall as $n^{-1/2}$ and the sum diverges: $h$ rises with infinite slope as $\rho \to 1$, the $\sqrt{1 - \rho}$ cusp that flattens the index to Eq.~(\ref{eq:jump}). For the ramp the terms fall as $n^{-3/2}$ and the sum converges: $h$ is smooth at $\rho = 1$, and the echo pattern returns the field's index.

\section{The echo density structure function}
\label{app:increment}

The index rule of Sec.~\ref{sec:theory}, Eq.~(\ref{eq:becho}), rests on one question: how much the echo density differs between two nearby points, and how that difference grows with their separation. This appendix quantifies this rate, by writing the mean squared difference in terms of $h(\rho)$, deriving the leading behaviour of $h$ at small separation for each link, and giving the coefficient of the abrupt onset in closed form.

Since $\langle g(F_1) g(F_2) \rangle = c_0^2 [1 + h(\rho)]$ and $\langle g^2 \rangle = c_0^2 [1 + h(1)]$, the mean squared difference of the echo density between two points of field correlation $\rho$ is
\begin{equation} \label{eq:msd}
    \langle [g(F_1) - g(F_2)]^2 \rangle = 2 c_0^2\, [h(1) - h(\rho)],
\end{equation}
so the structure function of the echo density, 
\begin{equation}
    \delta h(\varepsilon) \equiv h(1) - h(\rho),
\end{equation}
with $\varepsilon = 1 - \rho$; this is the structure function of $g(F)$ up to the constant $2 c_0^2$. To see why, write $F_2 = F_1 + \delta$; the difference $\delta$ is Gaussian with mean square $2\varepsilon$ exactly, since $\langle (F_1 - F_2)^2 \rangle = 2(1 - \rho)$.

For the abrupt onset, $g = \mathbb{1}(F > \nu)$, the squared difference is 1 when the pair straddles the threshold and 0 otherwise, so the left side of Eq.~(\ref{eq:msd}) is the straddling probability, and $\delta h$ is that probability divided by $2c_0^2 = 2Q(\nu)^2$. The pair straddles when $\nu$ lies between $F_1$ and $F_2$, an interval of length $|\delta|$; for small $\varepsilon$ the probability is the field's density at the level times the mean length, $\varphi(\nu) \langle |\delta| \rangle = 2\varphi(\nu)\sqrt{\varepsilon/\pi}$, and
\begin{equation} \label{eq:cuspI}
    \delta h_{\rm I}(\varepsilon) \simeq \frac{\varphi(\nu)}{Q(\nu)^2} \sqrt{\frac{\varepsilon}{\pi}} .
\end{equation}
The same result follows exactly from,
\begin{equation}
    1 + h_{\rm I} = \frac{\Phi_2(\nu, \nu; \rho)}{Q^2}
\end{equation}
with $\Phi_2(\nu, \nu; \rho)$ the probability that both points of a Gaussian pair of correlation $\rho$ exceed $\nu$, whose derivative with respect to $\rho$ is the bivariate normal density at $(\nu, \nu)$,
\begin{equation}
  \frac{d}{d\rho}\Phi_2(\nu, \nu; \rho) =   \frac{e^{-\nu^2/(1 + \rho)}}{2\pi\sqrt{1 - \rho^2}}.
\end{equation}
Integrating it from $\rho$ to 1 gives Eq.~(\ref{eq:cuspI}) at leading order. At $\nu = 0$ this is the arcsine law of clipped Gaussian noise, $1 + h_{\rm I} = 1 + (2/\pi)\arcsin\rho$ \cite{vanvleckSpectrumClippedNoise1966}, whose expansion at $\rho \to 1$ carries the same $\sqrt{1 - \rho}$ cusp.

For a link $g = (F - \nu)_+^a$ with $a > 0$ the squared difference collects two kinds of pair. Pairs with both points above threshold contribute $[g(F_1 + \delta) - g(F_1)]^2 \simeq g'(F_1)^2 \delta^2$, whose average is of order $\varepsilon$ whenever $\langle g'^2 \rangle$ is finite, that is, for $a > 1/2$. Straddling pairs contribute $g^2$ evaluated on the side above threshold, where the excess is at most $|\delta|$, so each contributes at most $|\delta|^{2a} \sim \varepsilon^a$, and with the straddling probability of order $\sqrt{\varepsilon}$ they contribute $\varepsilon^{a + 1/2}$ in total. The larger of the two terms at small $\varepsilon$ gives
\begin{equation}
    \delta h(\varepsilon) \propto \varepsilon^{\min(1,\, a + 1/2)},
\end{equation}
which is Eq.~(\ref{eq:becho}) once $\varepsilon \propto r^{\beta - d}$ and the correspondence between a structure function $r^\gamma$ and a spectrum $k^{-(\gamma + d)}$ are used. In the marginal case $a = 1/2$ both terms are of order $\varepsilon$ and $\langle g'^2 \rangle$ diverges logarithmically at the threshold, so $\delta h \propto \varepsilon \ln(1/\varepsilon)$: the index carries over with a logarithmic correction. For the ramp, $a = 1$, the straddling term is $\varepsilon^{3/2}$, subdominant to the interior term, and it is what makes the ramp's realised index drift slightly shallower as $\nu$ rises (Fig.~\ref{fig:chain}b). 
Evaluated numerically on the exact $h(\rho)$ of both links, the local exponent of $\delta h$ over $\varepsilon$ from 0.02 to 0.2 is within 0.01 of $1/2$ for the indicator at $\nu \le 1.5$, and 0.94, 0.91 and 0.88 for the ramp at $\nu = 0.5$, 1 and 1.5.

\section{Evaluation of the frozen-field spectra}
\label{app:numerics}

The limits of Sec.~\ref{sec:theory} hold at strong correlation, but the data are fitted over a finite and relatively narrow band, between the scales 5.5 to 22 km, under a definite outer scale. The slopes quoted for the frozen field in Secs.~\ref{sec:theory} and \ref{sec:sim}, and the theory lines of Figs.~\ref{fig:mechanism} and \ref{fig:chain}, come from evaluating the full structure factor over that band with the data's own fitting convention. This appendix records that evaluation, so that each quoted number can be traced to a spectrum, a link, a threshold and a fit, and records how the synthetic realisation in Fig.~\ref{fig:mechanism}a) and the static chain of Sec.~\ref{sec:sim} were drawn from the same spectrum.

The field's spectrum is the von K\'arm\'an form of Eq.~(\ref{eq:vk}) in $d = 2$ with $\beta = \bmeas$ and $k_0 = 2\pi/128$~km$^{-1}$; its correlation $\rho(r)$ is a Mat\'ern function of order $(\beta - 2)/2$, obtained by Hankel transform and normalised to $\rho(0) = 1$. The pair correlation of the echoes is formed from $\rho$ exactly rather than by truncating the series of Eq.~(\ref{eq:corr}): for the indicator, $1 + h_{\rm I} = \Phi_2(\nu, \nu; \rho)/Q(\nu)^2$ with $\Phi_2$ the probability that both points exceed $\nu$ (Appendix~\ref{app:increment}), and for the ramp by Price's theorem \cite{PriceUsefulTheoremNonlinear}, $c_0^2\, \dd h_{\rm R}/\dd\rho = \Phi_2(\nu, \nu; \rho)$, integrated from $\rho = 0$; both were checked against direct quadrature of the bivariate normal density. For the power onsets $(F - \nu)_+^a$ of Sec.~\ref{sec:index}, $h(\rho)$ is computed by Gauss--Legendre quadrature of the bivariate normal density for $\rho > 0.6$ and from 160 terms of the series~(\ref{eq:corr}) below; at $a = 0$ and 1 this reproduces the closed forms to $10^{-7}$ in slope. The structure factor follows from the two-dimensional Fourier transform of $h(\rho(r))$, computed as a Hankel transform by Gauss--Legendre quadrature in $r$, with the linear term $A_1 \rho$ transformed analytically to $A_1 P(k)$. The result is averaged over the logarithmic wavenumber rings used by the dynamic-structure-factor pipeline of Ref.~\cite{ivarsenExcursionsetStructureFactor2026} (30 rings from 120 to 2~km) and the slope is an unweighted straight line in $\log_{10} k|S - 1|$ against $\log_{10} k$ over the rings whose centres lie in 5.5--22~km, the fitting convention applied to the composite radar spectra in Sec.~\ref{sec:obs}. The field's own slope over the same rings, $-2.17$ rather than $1 - \beta = -2.2$, is the effect of the outer scale on a finite band.

\begin{figure*}[t]
  \includegraphics[width=.95\textwidth]{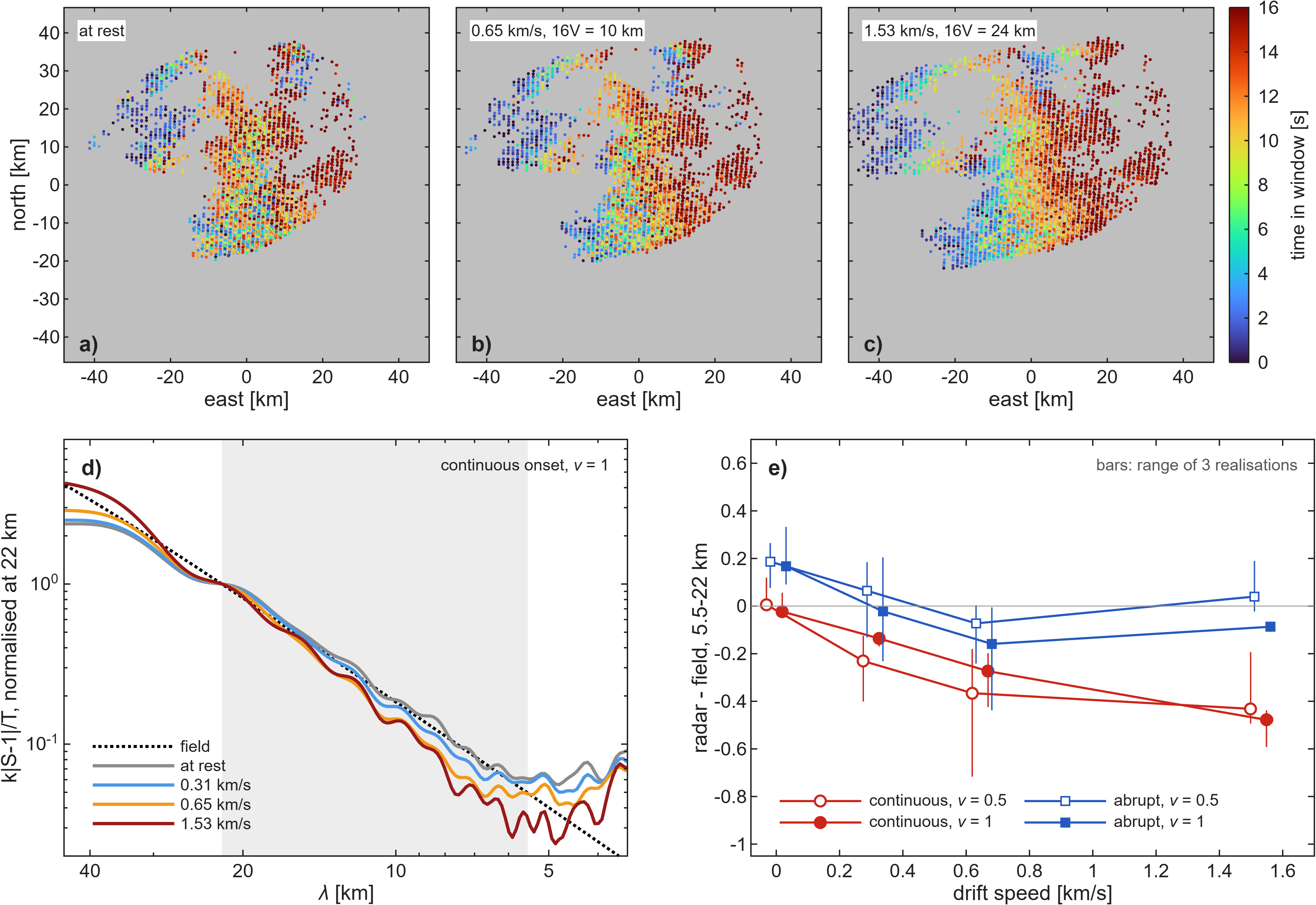}
  \caption{\label{fig:chainapp} The static chain. (a)--(c) The echoes of one 16-s window, coloured by time within the window, in a frame centred on the window's echoes. The patches are the excursion set $F > 1$ of one realisation of the field, populated under the continuous onset (echo density proportional to $F - 1$) and cut by the edge of the elliptical echo region; their edges are rough, as those of a field with Hurst exponent $\mathcal{H} = \hurst$ are. The three panels hold the same draws, with the pattern and its echo region at rest (a), where the pattern evolves in place, and drifting at 0.65 (b) and 1.53~km/s (c), where the drift spreads the draws along $\mathbf{V}$; $16V$ is the distance drifted within the window. (d) The processing chain's composites $k|S-1|/T$ of the continuous onset at $\nu = 1$ at the four speeds, with the field's spectrum (dotted), normalised at 22~km; shaded, the band of the fits. (e) Radar minus field index over 5.5--22~km against drift speed, for the continuous (red) and abrupt (blue) onsets at $\nu = 0.5$ (open) and 1 (filled): the composite of three realisations, with bars spanning the slopes of the single realisations.}
\end{figure*}

The realisation of Fig.~\ref{fig:mechanism}a--c) is a periodic 256-km box of $512 \times 512$ cells of 0.5~km, drawn by multiplying Gaussian white noise in Fourier space by $\sqrt{P(k)}$ of Eq.~(\ref{eq:vk}) and normalising the result to zero mean and unit variance; it illustrates the field, the excursion set and the two onsets along one cut, and plays no part in the numbers quoted.

The static chain of Sec.~\ref{sec:sim} and Fig.~\ref{fig:chain} uses the same spectrum and $\beta$ in the synthetic generator of Appendix~\ref{app:chain}, from which the echoes pass through the estimator, transfer function and composite of Sec.~\ref{sec:meas} without change; the slopes are fitted over 5.5--22~km on the estimator's own wavenumber grid in the same way. Appendix~\ref{app:chain} records the chain in full, with its prediction for the conjunctions sorted by speed.

\section{The static chain}
\label{app:chain}

Section~\ref{sec:sim} and Fig.~\ref{fig:chain} use the static processing chain at speeds of 0, 0.31, 0.65 and 1.53~km/s, and Sec.~\ref{sec:obs} compares this chain at 0.31, 0.65 and 1.53~km/s with the conjunctions sorted by the drift speed of their echo regions (Fig.~\ref{fig:speed}, Table~\ref{tab:onset_speed}). This appendix records that chain, so that each predicted value can be traced to a setting of the generator, the estimator and a fit.

\paragraph{Field.}
The driving field is a Gaussian field $F(\mathbf{x}, t)$ on a periodic square 256~km across, with cells of $\Delta x = 0.5$~km, in the plane perpendicular to the geomagnetic field. It is drawn in Fourier space, as phase screens of ionospheric irregularities are \cite{rinoStatisticalTheoryScintillation2011}, with the isotropic von K\'arm\'an spectrum $P(k)$ of Eq.~(\ref{eq:vk}), $\beta = \bmeas$ and an outer wavelength of 128~km. Each Fourier mode is advected by the drift velocity $\mathbf{V}$, as a frozen-in irregularity screen would drift \cite{rinoPowerLawPhase1979}, and renewed by an Ornstein--Uhlenbeck step every second \cite{gardinerStochasticMethods2009}, which gives each mode an exponential correlation in time; space-time Cox processes are likewise driven by evolving Gaussian fields \cite{brixSpacetimeMultiType2001,siinoJointSecondorderParameter2018}:
\begin{equation}
  \hat W_{\mathbf{k}}(t+1) = \rho(k)\, e^{-i\mathbf{k}\cdot\mathbf{V}}\, \hat W_{\mathbf{k}}(t)
  + \sqrt{1 - \rho(k)^2}\; \hat\eta_{\mathbf{k}}(t),
\end{equation}
\begin{equation}
  F(\mathbf{x}, t) \propto \mathrm{Re}\,\mathcal{F}^{-1}\!\left[\sqrt{P(k)}\;
  \hat W_{\mathbf{k}}(t)\right]\!(\mathbf{x}),
\end{equation}
where $\hat W_{\mathbf{k}}(0)$ and $\hat\eta_{\mathbf{k}}(t)$ are transforms of independent unit white noise and $F$ is scaled to unit variance. The renewal factor is $\rho(k) = \exp[-1~\mathrm{s}/\tau_c(k)]$, with the correlation time $\tau_c$ taken from the persistence of the echo pattern measured in Ref.~\cite{ivarsenExcursionsetStructureFactor2026} (its Fig.~4): ring by ring, a single exponential fitted to the median over 122 tracked events of $D(k, \Delta t)$ at delays of 1 to 16~s, which it matches within 0.02 in $\ln D$. Over 5.5--40~km this gives $\tau_c \simeq 8.2~\mathrm{s}\,(\lambda/10~\mathrm{km})^{1.17}$, about 4~s at 6~km and 29~s at 29~km; the measured rings from 4.9 to 57~km are used as they are, with that power law below and the last value above. The echo pattern is expected to decay at least as fast as the field \cite{ivarsenExcursionsetStructureFactor2026}, so the synthetic field evolves somewhat too fast; a chain with correlation times two to five times longer at 5--15~km leads to the same conclusions. In the frame moving with the pattern, structure in the band of the fits thus decorrelates within seconds to tens of seconds, while the pattern as a whole drifts at $\mathbf{V}$.

\paragraph{Echoes.}
The echo rate is the threshold response of Eq.~(\ref{eq:cox}), confined to an echo region,
\begin{equation}
  \Lambda(\mathbf{x}, t) = \lambda_0\, g\big(F(\mathbf{x}, t)\big)\,
  \mathbb{1}_{\mathcal{R}}(\mathbf{x} - \mathbf{V} t),
\end{equation}
where $\lambda_0$ is the density scale, $g$ the link, either the indicator or the ramp at the threshold $\nu$ (Sec.~\ref{sec:sf}), and $\mathbb{1}_{\mathcal{R}}$ equals one inside the region $\mathcal{R}$ and zero outside. The region is an ellipse centred on the origin, with semi-axes of 38.8 and 26.8~km (the area of the median echo footprint, 64.5~km across) and its long axis $20^\circ$ from the first coordinate axis; the shift $\mathbf{V} t$ carries it with the pattern. The scale $\lambda_0$ is set so that the first second holds 351 echoes on average, the archive's median density of 0.108 per km$^2$ per image. Each second the echoes are drawn afresh: every cell receives
\begin{equation}
  N_{ij}(t) \sim \mathrm{Poisson}\!\left[\Lambda(\mathbf{x}_{ij}, t)\, \Delta x^2\right]
\end{equation}
echoes, with $\mathbf{x}_{ij}$ the centre of cell $(i, j)$, placed uniformly inside it and displaced along $\mathbf{V}$ by a uniform fraction of one second's drift, the motion within one image. No echo is carried from one second to the next; the pattern persists and moves only through $F$.

\paragraph{Imaging.}
Each echo is given an altitude of $105 \pm 5$~km (kept within 92--125~km), carried along a straight field line (inclination $79^\circ$, declination $8^\circ$) to that altitude, quantised on the radar's lattice as seen from the radar's site ($0.1^\circ$ in azimuth and elevation, and range gates every 0.75~km, each echo assigned to a gate $r_g$ with probability proportional to $(1 - |R - r_g|/1.5~\mathrm{km})^2$, the power response of a matched filter to the 10-$\mu$s code chips), and carried back along the field line to 105~km, as the data are mapped (Sec.~\ref{sec:meas}). The synthetic positions therefore carry the radar's lattice, including the displacement $\delta h \cot I$ that its vertical discretisation causes on the 105-km surface.

\paragraph{Settings.}
The pattern and its echo region drift together at $\mathbf{V} = s\,(1.5,\, 0.3)$~km/s with $s = 0$, 0.2, 0.425 and 1, that is, at 0, 0.31, 0.65 and 1.53~km/s (Fig.~\ref{fig:chainapp}a--c shows one window at three of them). The links are the indicator and the ramp at $\nu = 0.5$ and 1 (and 1.5 at the speeds of Fig.~\ref{fig:chain}), the levels of Fig.~\ref{fig:threshold}, with three realisations of 256~s for each setting. 

The echoes of each 16-s window form one cluster, standing in for DBSCAN, and pass through the estimator of the data without change: the pair histogram on the bins of Sec.~\ref{sec:meas}, the bin-averaged Bessel kernels, $S = 1 + (N - 1)H$, the transfer function of Eq.~(\ref{eq:T}) at the cluster's median slant range, and the pair-weighted composite of $k|H|/T$ over the windows of all three realisations. Motion within a window, which is not corrected, steepens the composite over the band of the fits (Fig.~\ref{fig:chainapp}).

For Fig.~\ref{fig:speed} and Table~\ref{tab:onset_speed}, each composite is treated as the radar spectrum of a conjunction: its values above the composite's noise floor are averaged on the same 1/20-decade bins and fitted on the same seven sub-bands as the data (Sec.~\ref{sec:obs}). The field's slope on each sub-band is taken from its closed-form spectrum on the rings of Appendix~\ref{app:numerics}, and the difference, radar minus field, is the prediction. It compares with the measured radar minus Swarm where the satellite's index stands for the field's. Single realisations differ by 0.1--0.3 between adjacent sub-bands, which sets the resolution of the prediction.

For Table~\ref{tab:bookkeeping}, the steepening is the change of the slopes in Table~\ref{tab:chain} from 0.31~km/s, averaged over both onsets and $\nu = 0.5$ and 1: $-0.14$ at 0.65~km/s and $-0.16$ at 1.53~km/s (the drop of the points in Fig.~\ref{fig:chainapp}e). The data's index over the wavenumber band is the weighted mean of its sub-band slopes (Sec.~\ref{sec:obs}), which for a single power law equals the straight-line fit. The predicted radar index of a speed bin is the slowest bin's radar index plus this steepening plus the change of the Swarm index, and the 95\% intervals of the residual, observed minus predicted, come from resampling radar events. Two alternatives give residuals of $-0.24$ [$-1.01$, $+0.39$] and $-0.30$ [$-0.93$, $+0.40$] without smearing, and $-0.02$ [$-0.36$, $+0.25$] and $+0.42$ [$-0.10$, $+0.72$] for a field that stays flat while only the Swarm index changes; at these margins neither is excluded.


%

\end{document}